\documentclass[aps,prd,reprint,onecolumn,12pt,notitlepage,tightenlines,raggedbottom,floatfix,amsmath,amssymb,superscriptaddress]{revtex4-2}
\usepackage{graphicx}
\usepackage{xcolor,colortbl}
\usepackage{tikz}
\usetikzlibrary{arrows.meta,calc,positioning}
\usepackage{pgfplots}
\usepgfplotslibrary{groupplots}
\pgfplotsset{compat=1.18}
\usepackage{bm}
\usepackage{hyperref}
\hypersetup{colorlinks=false,pdfborder={0 0 0},pdftitle={Geometric folding, a finite renormalization scheme, and six-loop critical exponents of the three-dimensional Ising model},pdfauthor={R. Ferreira and P. R. S. Carvalho}}
\definecolor{cellgray}{gray}{0.90}
\newcommand{\dd}{\mathrm{d}}
\newcommand{\e}{\epsilon}
\newcommand{\Tr}{\operatorname{Tr}}
\newcommand{\B}{\mathcal B}
\tikzset{prop/.style={line width=0.65pt},vert/.style={circle,fill=black,inner sep=1.5pt},hub/.style={circle,draw=black,fill=gray!23,inner sep=2.0pt},axisarrow/.style={-{Latex[length=2mm]},thin}}
\newtheorem{theorem}{Theorem}
\newtheorem{lemma}{Lemma}
\newtheorem{proposition}{Proposition}
\newenvironment{proof}{\par\noindent\textit{Proof.}\ }{\unskip\nobreak\hfill\(\square\)\par\smallskip}
\begin{document}
\title{Geometric folding, a finite renormalization scheme, and six-loop critical exponents of the three-dimensional Ising model}
\author{R. Ferreira}
\email{r.f.silva@alumni.usp.br}
\affiliation{Universidade de S\~ao Paulo, Brazil}

\author{P. R. S. Carvalho}
\email{prscarvalho@ufpi.edu.br}
\affiliation{Departamento de F\'isica, Universidade Federal do Piau\'i
}
\date{December 20, 2026}
\begin{abstract}
We propose a geometric prescription for finite renormalization of the
short-range Ising field theory. We express its generating functional
using reflection folding, derive its diagrammatic rules in momentum
space, and evaluate the even and odd projections of the periods of
primitively divergent wheel graphs. Five principal
results connect these periods to a finite coupling redefinition:
exact folding, parity decomposition of the periods, selection among
parity sectors, invariance of the formal fixed-point exponents, and
preservation of leading factorial growth under the standard
large-order hypothesis. The odd sector fixes the cubic and quartic
target coefficients by a spectral and regularity criterion. We use
the full six-loop renormalization-group (RG) functions, two-dimensional
Ising endpoint information, and conformal Borel--Leroy resummation
with parameters selected by minimizing normalized transformed
coefficients. The resulting central estimates in three dimensions are
$\eta=0.03629757$, $\nu=0.62997450$, and $\omega=0.83008122$,
showing remarkable agreement with the conformal bootstrap estimates.
\end{abstract}
\maketitle
\lefthyphenmin=2\relax\righthyphenmin=3\relax

\section{Introduction}
A magnet near its critical temperature is a clear example of a system in which local interactions produce correlations at very large distances. The spin at one lattice site interacts only with its neighbors, while the collective response extends across many sites. For the nearest-neighbor model the Hamiltonian is $\mathcal H=-J_0\sum_{\langle ij\rangle}s_i s_j$, with $s_i=\pm1$ and $J_0>0$. The correlation length grows as the temperature approaches its critical value, $\xi\sim |T-T_c|^{-\nu}$. At criticality the connected spin correlation function decays as $r^{-(d-2+\eta)}$. The universal scaling laws are insensitive to most details of the crystal lattice. For a scalar order parameter with $\mathbb Z_2$ symmetry, they define the Ising universality class \cite{ising,onsager,fisherreview,PV}.

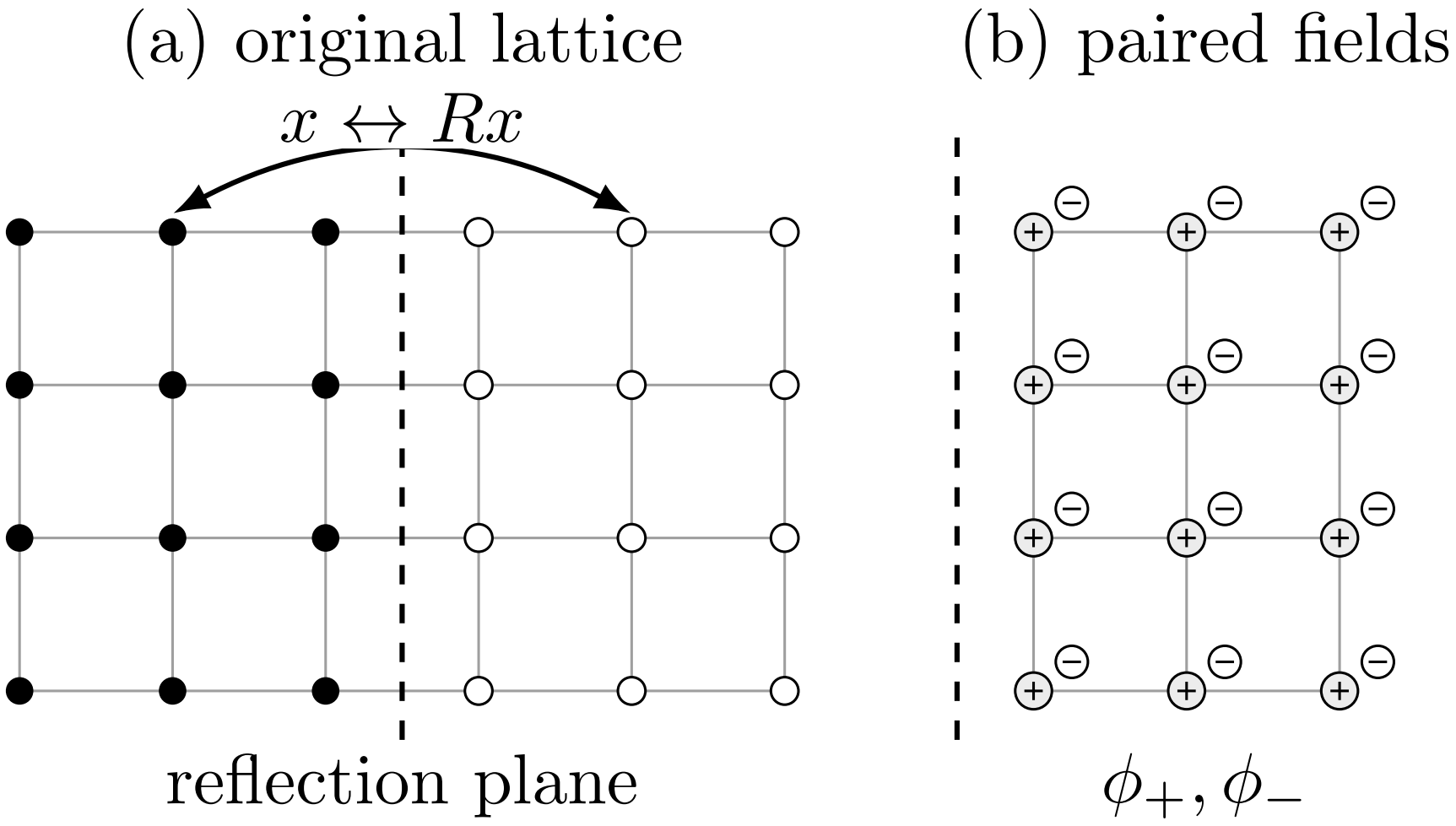
\begin{figure}[t]
\centering
\resizebox{.70\columnwidth}{!}{%
\begin{tikzpicture}[every node/.style={font=\small},x=.83cm,y=.83cm]
% Filled and open circles identify the two sides of the geometric reflection.
\foreach \i in {0,...,5}{\foreach \j in {0,...,3}{
 \ifnum\i<5 \draw[gray!75] (\i,\j)--(\i+1,\j);\fi
 \ifnum\j<3 \draw[gray!75] (\i,\j)--(\i,\j+1);\fi
}}
\foreach \i in {0,...,5}{\foreach \j in {0,...,3}{
 \ifnum\i<3 \fill[black](\i,\j)circle(.09);\else\draw[black,fill=white](\i,\j)circle(.09);\fi
}}
\draw[dashed,thick] (2.5,-.32)--(2.5,3.65);
\draw[thick,{Latex[length=2mm]}-{Latex[length=2mm]}] (1,3.12) to[bend left=28] node[above,fill=white,inner sep=1pt]{$x\leftrightarrow Rx$} (4,3.12);
\node at(2.5,-.62){reflection plane};
\node at(2.5,4.23){(a) original lattice};
\begin{scope}[xshift=5.5cm]
\foreach \i in {0,...,2}{\foreach \j in {0,...,3}{
 \ifnum\i<2 \draw[gray!75](\i,\j)--(\i+1,\j);\fi
 \ifnum\j<3 \draw[gray!75](\i,\j)--(\i,\j+1);\fi
}}
\foreach \i in {0,...,2}{\foreach \j in {0,...,3}{
 \draw[fill=gray!15](\i,\j)circle(.12);
 \draw(\i-.06,\j)--(\i+.06,\j);\draw(\i,\j-.06)--(\i,\j+.06);
 \draw[fill=white](\i+.25,\j+.19)circle(.105);
 \draw(\i+.19,\j+.19)--(\i+.31,\j+.19);
}}
\draw[dashed,thick](-.5,-.32)--(-.5,3.65);
\node at(1.12,4.23){(b) paired fields};
\node at(1.12,-.62){$\phi_+,\phi_-$};
\end{scope}
\end{tikzpicture}}
\caption{Geometric motivation in a two-dimensional lattice slice. In (a), filled and open circles identify opposite sides of the reflection plane, while the curved arrow identifies a reflection pair. The marker styles encode spatial position rather than spin orientation. In (b), each pair is represented by its even ($+$) and odd ($-$) field combinations, with the original bonds retained in the transformed interactions. Vector drawing prepared with ChatGPT-assisted TikZ code.}
\label{fig:lattice}
\end{figure}

The lattice picture suggests a geometric question: can we retain
all the microscopic variables while reorganizing the perturbative
calculation into symmetry sectors, some of which contribute with
smaller spectral weights to the diagrammatic integrals? Figure~\ref{fig:lattice} illustrates the idea. Points separated by a reflection plane are paired and represented by their symmetric and antisymmetric combinations. The exchange interactions and bulk critical correlations remain unchanged under this change of representation. Our aim is to use the resulting geometry to organize the perturbative field-theory expansion.

The standard field-theory description emerged from the renormalization group (RG) of Wilson and Fisher \cite{WilsonFisher,WilsonKogut}. A local scalar $\phi^4$ theory in $d=4-\e$ permits a systematic expansion about the Gaussian fixed point. Diagrammatic renormalization, renormalization constants, and fixed-point calculations are developed in Refs.~\cite{Kleinert,ZJ,Amit}. For $d=3$, the expansion parameter is unity, and the perturbative series is asymptotic rather than ordinarily convergent. The large-order analysis of instanton contributions and conformal Borel techniques provide a way to extract finite information from such a series \cite{Lipatov,Brezin,LeGuillou,Guida}. Six-loop RG functions are available in minimal subtraction (MS) \cite{tHooft,KP}; parts of the expansion have since reached seven and eight loops \cite{Schnetz18,Schnetz23}.

Numerical conformal-bootstrap studies provide highly accurate nonperturbative reference values for the critical exponents \cite{ElShowk,Kos,Chang,Reehorst}. The recent seven- and eight-loop calculation of Ref.~\cite{Shapoval} represents a remarkable achievement in perturbative field theory, combining high-order RG information with conformal and homographic transformations. 

Geometric representations also have a history in models with genuine long-range interactions. The RG for long-range spin systems was developed in Refs.~\cite{FMN,Sak}; the fractional kinetic term in the continuum leads to a nonlocal propagator. The extension construction of Caffarelli and Silvestre \cite{CS} gives a local representation in an additional coordinate. Paulos \textit{et al.} used a related defect description to establish conformal invariance of the long-range Ising theory \cite{Paulos}, and the crossover between short- and long-range critical behavior has been studied using complementary field-theory descriptions \cite{Behan}. High-order perturbative work on long-range quartic theories illustrates the additional difficulties of their loop integrals \cite{Benedetti,BenedettiCorr}. Here we develop a finite coupling prescription for the usual short-range theory.

The familiar folding trick represents fields on two sides of an interface as fields on a half-space. It has been used in the study of defect lines in the two-dimensional Ising model \cite{OshikawaAffleck}; an even/odd construction for free scalar fields appears, for example, in Eq.~(5.7) of Ref.~\cite{Chalabi}. Our proposal is to use this established field transformation to construct a geometric finite renormalization scheme for the bulk scalar theory. The first ingredient is an evaluation of the parity projections of primitive wheel periods in a class of graphs with a universal vertex. The second is the selection among three prescribed parity choices through their spectral weights and the regularity of the resulting coordinate. The resulting period coefficients enter prescribed cubic and quartic corrections to the fixed-point coordinate of a finite coupling redefinition. Finite renormalizations and their effects on finite-order perturbation theory are familiar \cite{Collins,Muta,IIM,Stevenson}; scheme dependence of RG flows and Borel summability in scalar field theory has also been studied in Ref.~\cite{Sberveglieri}. Our prescription specifies the finite terms using the projected primitive periods. We then resum the full RG series in this coordinate, whose leading factorial growth is preserved under the standard large-order hypothesis. The selected diagram geometry thereby specifies how to reorganize the original perturbative series.

Section~\ref{sec:main} formulates the main results and their logical dependencies. The proofs follow the usual field-theory sequence. Section~\ref{sec:fold} starts from the generating functional and derives the folded propagators, vertices, and correlation functions. Section~\ref{sec:periods} evaluates the reflection projection for a class of primitive diagrams. Section~\ref{sec:rg} presents our proposal, connecting the projected periods to the RG through an explicit finite coupling transformation. We then study the large-order behavior, resummation, and numerical estimates in Secs.~\ref{sec:large}--\ref{sec:results}. The sixth-order calculation selects the resummation parameters by minimizing normalized transformed coefficients. The resulting central estimates show remarkable agreement with the conformal bootstrap estimates.

\section{Main results}
\label{sec:main}
The starting point is an exact reflection of the scalar-field variables in a regulated theory. The calculation then passes from the field representation to a small class of logarithmically divergent four-point graphs. It is useful to distinguish the following five statements, since each answers a different physical question.
\begin{enumerate}
\item Theorem~\ref{thm:fold} establishes the equality of the original and folded generating functionals. Lemma~\ref{lem:cycle} gives the corresponding cancellation of image terms inside an arbitrary connected graph.
\item Theorem~\ref{thm:periods} evaluates the reflection components of the wheel period. Its proof uses the classification of graphs with a universal vertex in Lemma~\ref{lem:class} and the angular multiplicities of Lemma~\ref{lem:harmonics}.
\item Theorem~\ref{thm:selection} proves that the odd sector is the unique spectrally minimal and regular choice among the three prescribed quartic maps.
\item Theorem~\ref{thm:scheme} constructs the finite coupling transformation for the prescribed target and proves the formal equality of fixed-point exponents.
\item Theorem~\ref{thm:asymp} proves the preservation of the leading factorial growth for the resulting polynomial composition, under the stated large-order hypothesis.
\end{enumerate}
The definition of the coupling target will be our geometric prescription. Its coefficients come from the projected primitive residues, while the other contributions to the beta function and the anomalous dimensions remain in the transformed RG functions. The numerical calculation combines this construction with endpoint information and a conformal Borel--Leroy approximant. Proposition~\ref{prop:resum} establishes the properties of that finite approximant; the six-loop exponent estimates and their stability diagnostics are then evaluated in Sec.~\ref{sec:results}. In this way the mathematical statements are separated from the numerical evidence on the accuracy of the resummation.

\section{The generating functional and the geometric fold}
\label{sec:fold}
\subsection{Ordinary scalar theory}
We start from the same field theory that describes the short-range Ising universality class in the usual perturbative RG. With $\lambda_0=16\pi^2g_0$, the Euclidean action is
\begin{equation}
 S[\phi_0]=\int\dd^d x\,
 \left[\tfrac12(\partial\phi_0)^2+\tfrac12m_0^2\phi_0^2+
 \tfrac{\lambda_0}{4!}\phi_0^4\right].
 \label{eq:action}
\end{equation}
In what follows, we first regulate the theory in an integer
dimension using a finite reflection-preserving regulator
(e.g., a finite reflection-symmetric lattice). For the integral
identities, we also assume a positive-definite Gaussian quadratic
form and a stable quartic interaction, $\lambda_0\geq0$;
perturbative identities are understood as formal series. The continuum free-space expressions below denote the corresponding kernels before regularization. The normalized generating functional is
\begin{equation}
 Z[J]=\frac{\int\mathcal D\phi_0\, e^{-S[\phi_0]+(J,\phi_0)}}
 {\int\mathcal D\phi_0\,e^{-S[\phi_0]}}.
 \label{eq:Z}
\end{equation}
Here $(J,\phi_0)=\int J(x)\phi_0(x)\dd^dx$. Writing $W=\ln Z$ and $\Phi=\delta W/\delta J$, we define the effective action by
\begin{equation}
 \Gamma[\Phi]=(J,\Phi)-W[J].
 \label{eq:Legendre}
\end{equation}
Derivatives of $\Gamma$ at the symmetric vacuum generate the one-particle-irreducible (1PI) functions; derivatives of $W$ give connected Green functions. Completing the Gaussian square gives $Z_0[J]=\exp[(J,G_0J)/2]$, with
\begin{equation}
 G_0(x-x')=\int\frac{\dd^dp}{(2\pi)^d}
 \frac{e^{ip\cdot(x-x')}}{p^2+m_0^2}.
 \label{eq:propfree}
\end{equation}
The usual expansion is obtained by applying
$\exp[-(\lambda_0/4!)\int\dd^dx\,\delta_J^4]$ to $Z_0$, followed by normalizing at $J=0$ \cite{Kleinert,ZJ,Amit}. We now perform the reflection before making this expansion.

\subsection{Fields of definite parity}
Let $x=(\bm x,y)$, $Rx=(\bm x,-y)$, and $H=\{x:y>0\}$. The geometric operation pairs the two values of the field:
\begin{align}
 \phi_s(x)&=\frac{\phi_0(x)+s\phi_0(Rx)}{\sqrt2},\nonumber\\
 J_s(x)&=\frac{J(x)+sJ(Rx)}{\sqrt2},\quad s=\pm.
 \label{eq:fold}
\end{align}
The inverse is $\phi_0(x)=(\phi_++\phi_-)/\sqrt2$ and
$\phi_0(Rx)=(\phi_+-\phi_-)/\sqrt2$. Boundary data are inherited from the original field. For example, a reflection-paired lattice regulator can place its reflection plane between layers, so every site belongs to a pair; in the continuum representation the free even and odd modes have Neumann and Dirichlet conditions, respectively.

\begin{theorem}[Exact geometric folding]\label{thm:fold}
For a finite reflection-preserving regulator of the stable scalar theory, with the original gluing data retained and both parity fields included, Eq.~\eqref{eq:fold} is an invertible change of variables. In the local continuum notation its action is
\begin{align}
 S_{\rm f}=\int_H\dd^dx\,\bigg\{&
 \tfrac12\sum_{s=\pm}[(\partial\phi_s)^2+m_0^2\phi_s^2]\nonumber\\
 &+\tfrac{\lambda_0}{2\,4!}
 (\phi_+^4+6\phi_+^2\phi_-^2+\phi_-^4)\bigg\}.
 \label{eq:foldaction}
\end{align}
The source-dependent identities are
\begin{align}
 Z[J]&=Z_{\rm f}[J_+,J_-],&
 W[J]&=W_{\rm f}[J_+,J_-],\nonumber\\
 \Gamma[\Phi]&=\Gamma_{\rm f}[\Phi_+,\Phi_-].
 \label{eq:foldidentity}
\end{align}
Consequently both connected and 1PI functions transform by the same orthogonal matrix on every external field index. The identities hold coefficientwise in the interaction expansion.
\end{theorem}
\begin{proof}
On each pair the matrix in Eq.~\eqref{eq:fold} is
$O=2^{-1/2}\bigl(\begin{smallmatrix}1&1\\1&-1\end{smallmatrix}\bigr)$,
with $O^TO=1$ and $|\det O|=1$. Thus the regulated measure, the quadratic form and the source pairing are transported by $O$. For the derivative normal to the plane, the sign in differentiating $\phi_0(Rx)$ cancels in the squared gradient. For the interaction,
\begin{align}
 &\phi_0(x)^4+\phi_0(Rx)^4\nonumber\\
 &\qquad=\tfrac14[(\phi_++\phi_-)^4+(\phi_+-\phi_-)^4]\nonumber\\
 &\qquad=\tfrac12(\phi_+^4+6\phi_+^2\phi_-^2+\phi_-^4).
\end{align}
Both integrals in Eq.~\eqref{eq:Z} are transformed into the corresponding folded integrals. Taking the logarithm gives the second identity. The source pairing obeys $(J,\Phi)=(J_+,\Phi_+)_H+(J_-,\Phi_-)_H$, so the Legendre transformation gives the third. The chain rule on the external indices then proves the statement about derivatives. Expansion of the same regulated identity in $\lambda_0$ (as a formal perturbative series) gives equality at each order.
\end{proof}
For a regulator with fixed-plane degrees of freedom, their original action and measure are retained as well. The statement concerns the regulated equivalence and its perturbative expansion; dimensional regularization is subsequently applied to the reconstructed bulk integrals. In physical terms, the fold brings reflected locations into the same half-space representation while retaining their independent field information. It preserves the bulk magnet and its universality class.

\subsection{Folded generating functional and momentum-space rules}
Applying Eq.~\eqref{eq:fold} to both ends of the free propagator gives
\begin{align}
 G_\pm(x,x')&=G_0(x-x')\pm G_0(x-Rx'),\\
 G_{+-}(x,x')&=0.
 \label{eq:images}
\end{align}
For instance, the four terms from the even pair are
$(G_0(x-x')+G_0(x-Rx')+G_0(Rx-x')+G_0(Rx-Rx'))/2$.
Reflection invariance yields the image propagators above. Thus
\begin{align}
 Z_{0{\rm f}}[J_f]&=\exp\left[\tfrac12\sum_s(J_s,G_sJ_s)_H\right],\\
 {\cal D}_{\rm f}&=\tfrac1{48}\int_H\dd^dx\,
 (\delta_+^4+6\delta_+^2\delta_-^2+\delta_-^4),\\
 Z_{\rm f}[J_f]&=
 \frac{e^{-\lambda_0{\cal D}_{\rm f}}Z_{0{\rm f}}[J_f]}
 {\left.e^{-\lambda_0{\cal D}_{\rm f}}Z_{0{\rm f}}[J_f]\right|_{J_f=0}},
 \label{eq:Zoperatorf}
\end{align}
where $J_f=(J_+,J_-)$ and $\delta_s=\delta/\delta J_s(x)$. The folded connected functional is $W_{\rm f}=\ln Z_{\rm f}$, and the effective action is the Legendre transform with respect to both sources. At tree level it has the polynomial interaction of Eq.~\eqref{eq:foldaction}. The symmetry of that polynomial means that each ordered vertex with an even number of odd legs has weight $-\lambda_0/2$. For the mixed vertex the factor $6$ multiplies $2!2!$, giving the same factor $4!$ as for four legs of one parity. The other ordered vertices vanish.
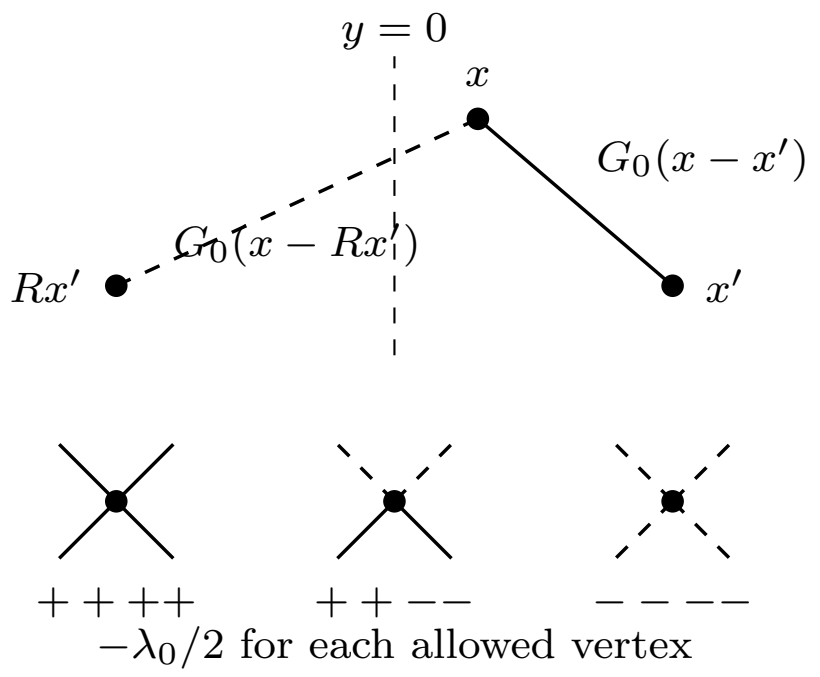
\begin{figure}[t]
\centering
\begin{tikzpicture}[scale=.92,every node/.style={font=\scriptsize}]
\draw[dashed] (0,-.85)--(0,1.3);
\node at(0,1.48){$y=0$};
\coordinate(x)at(.6,.85);\coordinate(z)at(2.0,-.35);\coordinate(zr)at(-2.0,-.35);
\draw[prop](x)--(z) node[midway,above right]{$G_0(x-x')$};
\draw[prop,dashed](x)--(zr) node[midway,below]{$G_0(x-Rx')$};
\node[vert,label=above:$x$]at(x){};\node[vert,label=right:$x'$]at(z){};\node[vert,label=left:$Rx'$]at(zr){};
\begin{scope}[yshift=-1.9cm]
\foreach \t/\s/\lab in {0/0/{$++++$},1/2/{$++--$},2/4/{$----$}} {
 \begin{scope}[xshift=\t*2.0cm-2.0cm]
 \node[vert]at(0,0){};
 \foreach \i in {1,...,4}{\pgfmathsetmacro{\ang}{45+90*(\i-1)}
 \ifnum\i>\s \draw[prop](0,0)--(\ang:.58);\else \draw[prop,dashed](0,0)--(\ang:.58);\fi}
 \node at(0,-.73){\lab};
 \end{scope}}
\node at(0,-1.05){$-\lambda_0/2$ for each allowed vertex};
\end{scope}
\end{tikzpicture}
\caption{Image terms of the propagators (top) and the three quartic vertices (bottom). In the lower panel solid and dashed legs denote even and odd fields. Vector drawing prepared with ChatGPT-assisted TikZ code.}
\label{fig:rules}
\end{figure}

The Fourier transform in $\bm x$ and the sine or cosine transform in $y>0$ diagonalize the free quadratic form. Set
$f_+(k,y)=\sqrt{2/\pi}\cos ky$ and
$f_-(k,y)=\sqrt{2/\pi}\sin ky$ for $k>0$.
Their orthogonality is the Fourier transform of even and odd extensions \cite[Chap.~8]{Folland}. The propagator in either sector is
$(\bm p^2+k^2+m_0^2)^{-1}$, and for an even number of odd legs the vertex is
\begin{align}
 &-\tfrac{\lambda_0}{2}(2\pi)^{d-1}
 \delta^{(d-1)}\!\left(\sum_i\bm p_i\right)
 \int_0^\infty\dd y\,\prod_{i=1}^4f_{s_i}(k_i,y).
 \label{eq:momentumvertex}
\end{align}
Using exponential representations for the sine and cosine factors, the product is even in $y$; the half-line integral equals half the full-line integral. Explicitly, it is
\begin{equation}
 \frac1{4\pi}\sum_{\sigma_i=\pm1}
 \prod_{i:s_i=-}\frac{\sigma_i}{i}\,
 \delta\left(\sum_j\sigma_jk_j\right).
 \label{eq:normalmom}
\end{equation}
This signed sum expresses the usual normal-momentum conservation in the parity basis.

\subsection{Reconstruction of Feynman diagrams}
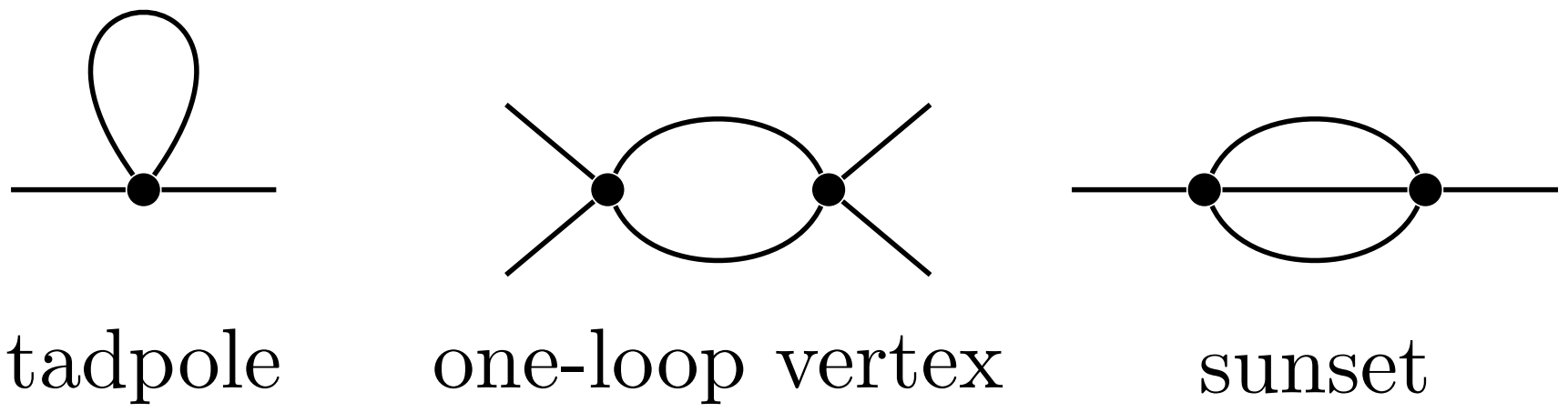
\begin{figure}[t]
\centering
\resizebox{.70\columnwidth}{!}{%
\begin{tikzpicture}[every node/.style={font=\small}]
\begin{scope}
\node[vert](v)at(0,0){};\draw[prop](-.6,0)--(v)--(.6,0);
\draw[prop](v).. controls(-.75,1.05)and(.75,1.05)..(v);
\node at(0,-.8){tadpole};
\end{scope}
\begin{scope}[xshift=2.6cm]
\node[vert](l)at(-.5,0){};\node[vert](r)at(.5,0){};
\draw[prop](l)to[bend left=65](r);\draw[prop](l)to[bend right=65](r);
\foreach \a in {140,220}\draw[prop](l)--++(\a:.6);
\foreach \a in {40,-40}\draw[prop](r)--++(\a:.6);
\node at(0,-.8){one-loop vertex};
\end{scope}
\begin{scope}[xshift=5.3cm]
\node[vert](l)at(-.5,0){};\node[vert](r)at(.5,0){};
\draw[prop](l)to[bend left=65](r);\draw[prop](l)--(r);\draw[prop](l)to[bend right=65](r);
\draw[prop](l)--++(180:.6);\draw[prop](r)--++(0:.6);
\node at(0,-.8){sunset};
\end{scope}
\end{tikzpicture}}
\caption{Standard two- and four-point topologies. Sector labels organize the same internal graph. Vector drawing prepared with ChatGPT-assisted TikZ code.}
\label{fig:lowgraphs}
\end{figure}

We can illustrate the cancellation of images directly. Write $A=G_0(x-x')$ and $B=G_0(x-Rx')$. The one-loop tadpole for an even external pair is
\begin{equation}
 \frac{\lambda_0}{4}(G_++G_-)(x,x)
 =\frac{\lambda_0}{2}G_0(0).
\end{equation}
In the four-point bubble with four even external legs, the internal pair can be $++$ or $--$. Its kernel, per channel, is
$-\lambda_0^2(G_+^2+G_-^2)/8
=-\lambda_0^2(A^2+B^2)/4$.
For the two-loop sunset with even external legs it is
\begin{align}
 -\frac{\lambda_0^2}{24}(G_+^3+3G_+G_-^2)
 =-\frac{\lambda_0^2}{6}(A^3+B^3).
 \label{eq:sunset}
\end{align}
The factor three counts the assignments with two odd internal lines. The odd external pair has the same expression with $A^3-B^3$. These are the parity projections of the conventional kernels. Figure~\ref{fig:lowgraphs} shows the corresponding topologies. An arbitrary graph has the following cancellation mechanism.
\begin{lemma}[Cycle-cut orthogonality]\label{lem:cycle}
Let a connected internal graph have $V$ vertices, $I$ lines and $L=I-V+1$ loops. Put $s_e=(-1)^{x_e}$ on each line, $x_e\in\mathbb F_2$, and let $r\in\mathbb F_2^V$ give the external odd charges. If $\sum_vr_v=0$, the vertex rule is $\partial x=r$ and the allowed assignments form an affine space of size $2^L$. For any image choice $\delta\in\mathbb F_2^I$,
\begin{equation}
 \sum_{\partial x=r}(-1)^{x\cdot\delta}
 =\begin{cases}
 2^L(-1)^{x_0\cdot\delta},&\delta\in\operatorname{im}\partial^T,\\
 0,&\text{otherwise},
 \end{cases}
 \label{eq:character}
\end{equation}
where $x_0$ is one solution. For odd total charge the sum is empty.
\end{lemma}
\begin{proof}
The incidence matrix has rank $V-1$: a spanning tree gives $V-1$ independent columns and the sum of all rows vanishes. The rank-nullity identity gives $\dim\ker\partial=L$. The image consists of the vectors with zero total charge, so in the even case the solution set is $x_0+\ker\partial$. Substituting this into the sum gives
$(-1)^{x_0\cdot\delta}\sum_{c\in\ker\partial}(-1)^{c\cdot\delta}$.
If some cycle has odd character, translation by that cycle pairs opposite signs. Otherwise all terms equal one. The annihilator of the cycle space is the cut space $\operatorname{im}\partial^T$ \cite{Diestel}, which proves Eq.~\eqref{eq:character}. A self-loop gives a zero incidence column and hence obeys the same argument.
\end{proof}
Indeed, expand the graph product
$\prod_e(A_e+(-1)^{x_e}B_e)$, where
$A_e=G_0(x_v-x_{v'})$ and $B_e=G_0(x_v-Rx_{v'})$.
A term containing images on the set $\delta$ has exactly the coefficient in Eq.~\eqref{eq:character}. When $\delta=\partial^T t$ the images correspond to reflecting the vertices for which $t_v=1$. The two choices $t$ and $t+1$ give the same internal cut, so one reference vertex can be fixed. Together with the orthogonal factors on external legs and the vertex factors of Eq.~\eqref{eq:Zoperatorf}, the surviving terms reconstruct the original integration over the reflected domains. This is the diagrammatic realization of Theorem~\ref{thm:fold}. The same topologies, with additional sector labels, generate the folded perturbative series.

\subsection{Bulk renormalization and subdivergences}
Use dimensional regularization and minimal subtraction (MS) \cite{tHV,Hepp,Zimmermann}, with
\begin{equation}
 \phi_0=Z_\phi^{1/2}\phi,\quad
 m_0^2=Z_{m^2}m^2,\quad g_0=\mu^\e g Z_g,\quad d=4-\e.
 \label{eq:Zren}
\end{equation}
Here $Z_g$ includes the field factors. For orientation, the usual one-loop bubble pole in these conventions is
\begin{align}
 I(p)&=\mu^\e\int\frac{\dd^dq}{(2\pi)^d}
 \frac1{(q^2+m^2)((p+q)^2+m^2)}\nonumber\\
 &=\frac{\mu^\e\Gamma(\e/2)}{(4\pi)^{d/2}}
 \int_0^1\dd x\,[m^2+x(1-x)p^2]^{-\e/2}\nonumber\\
 &=\frac{2}{16\pi^2\e}+O(1).
\end{align}
Summing the three channels gives $Z_g=1+3g/\e+O(g^2)$ after the counterterm is added. This explains the one-loop normalization used below.
For a graph $\mathcal G$ with subdivergences, let $K_\e$ extract poles and let $\gamma$ denote proper ultraviolet (UV)-divergent subgraphs. The prepared graph and counterterm obey the usual recursion
\begin{align}
 \overline R\mathcal G
 &=\mathcal G+\sum_{\{\gamma_i\}}
 \left(\prod_i C(\gamma_i)\right)\mathcal G/\{\gamma_i\},
 \nonumber\\
 C(\mathcal G)&=-K_\e\overline R\mathcal G .
 \label{eq:forest}
\end{align}
The sum is over nonempty compatible disjoint sets of proper UV-divergent 1PI subgraphs, with nested subtractions supplied recursively. The forest construction accounts for overlapping divergences \cite{Hepp,Zimmermann}. Because reconstruction first restores the ordinary bulk integrands and their external field indices, the recursive subtractions and bulk MS functions are those of the original theory. Separate sector contributions share the inherited gluing; they are combined before identifying bulk pole parts. The complete six-loop functions used in this work are the published MS functions of Ref.~\cite{KP}. The following geometric construction concerns a selected class of primitive residues, which will determine a finite redefinition of the coupling in those complete functions.

\section{Primitive periods and the odd spectral sector}
\label{sec:periods}
\subsection{Primitive graphs with a universal vertex}
We select primitive logarithmically divergent four-point graphs possessing a vertex connected directly to every other internal vertex. Such a vertex is called a universal vertex in graph terminology \cite{Diestel}. This restriction specifies the class of diagrams used to define the finite coupling redefinition. The distinction between the selected primitive class and the full perturbation series is important.

\begin{lemma}[Universal vertices]\label{lem:class}
In scalar $\phi^4$ theory, the connected primitive 1PI four-point graphs with a universal vertex and loop order $L\ge2$ are, up to graph isomorphism, the three-loop wheel $W_3=K_4$ and the four-loop wheel $W_4$.
\end{lemma}
\begin{proof}
With $V$ vertices and $I$ internal edges, $4V=2I+4$ and $L=I-V+1$, giving $V=L+1$ and $I=2L$. A universal vertex has at least $L$ lines, so $L\le4$ by quartic valence. A self-loop or parallel-edge pair gives a proper UV-divergent subgraph for $L\ge2$; hence a primitive graph in this range is simple. At $L=2$ the required four edges on three vertices are impossible. At $L=3$ the six edges give $K_4$. At $L=4$ the center uses four lines, leaving four edges between the other four vertices. A simple graph on four vertices with four edges is a cycle or a triangle with a pendant edge. In the latter case the triangle and the center form a divergent $K_4$ subgraph. In the former case one obtains $W_4$. For each wheel, every proper vertex subset of size $k\ge2$ has fewer than $2(k-1)$ induced edges, so the corresponding proper subgraphs have negative superficial degree of divergence. Each wheel remains connected after deleting any single edge. This proves primitivity and the 1PI property.
\end{proof}
\begin{figure}[t]
\centering
\begin{tikzpicture}[scale=.95,every node/.style={font=\small}]
\begin{scope}[xshift=-1.53cm]
\coordinate(h)at(0,0);
\foreach \i/\ang in {1/90,2/210,3/330}{\coordinate(p\i)at(\ang:.85);}
\draw[prop](p1)--(p2)--(p3)--cycle;
\foreach \i/\ang in {1/90,2/210,3/330}{\draw[prop](h)--(p\i)--++(\ang:.42);\node[vert]at(p\i){};}
\draw[prop](h)--++(150:.9);
\node[hub]at(h){};\node at(0,-1.38){$W_3$};
\end{scope}
\begin{scope}[xshift=1.65cm]
\coordinate(h)at(0,0);
\foreach \i/\ang in {1/45,2/135,3/225,4/315}{\coordinate(p\i)at(\ang:.94);}
\draw[prop](p1)--(p2)--(p3)--(p4)--cycle;
\foreach \i/\ang in {1/45,2/135,3/225,4/315}{\draw[prop](h)--(p\i)--++(\ang:.42);\node[vert]at(p\i){};}
\node[hub]at(h){};\node at(0,-1.38){$W_4$};
\end{scope}
\end{tikzpicture}
\caption{The two primitive wheels in the class with a universal vertex. Gray marks the hub. The external leg from the hub of $W_3$ crosses an internal edge without a vertex at the crossing. Vector drawing prepared with ChatGPT-assisted TikZ code.}
\label{fig:wheels}
\end{figure}
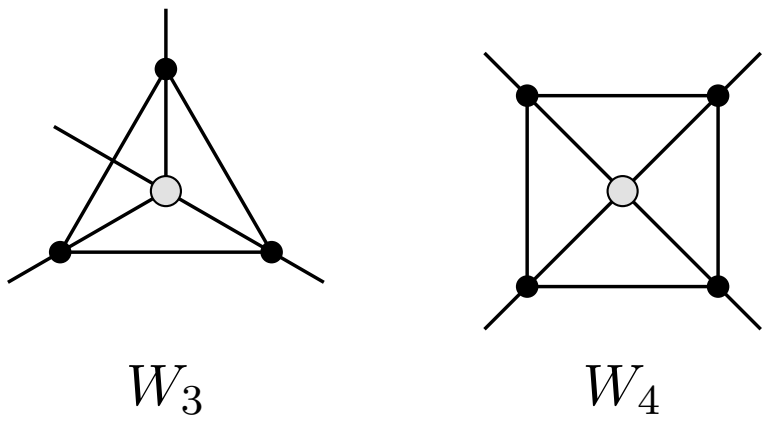

The universal one-loop bubble supplies the usual linear coefficient of the RG function. Lemma~\ref{lem:class} then gives precisely two higher orders in this selected primitive class. The other diagrams remain in the full MS functions. The conventional wheel periods are well established \cite{BroadhurstWheels,Broadhurst,BrownSchnetz,SchnetzPeriods,PanzerSchnetz},
\begin{equation}
 P(W_L)=C_L\zeta(2L-3),\qquad C_L=\binom{2L-2}{L-1},
 \label{eq:wheelperiod}
\end{equation}
for $L\ge3$. In particular, $P(W_3)=6\zeta(3)$ and $P(W_4)=20\zeta(5)$. We now resolve these periods into two components by the same Cartesian reflection as in Eq.~\eqref{eq:fold}.

\subsection{Radial representation and reflection}
\begin{figure}[t]
\centering
\resizebox{.70\columnwidth}{!}{%
\begin{tikzpicture}[every node/.style={font=\small}]
\foreach \r in {.42,.82,1.22}{\draw[gray!70](0,0)circle(\r);}
\draw[dashed](0,-1.5)--(0,1.5);
\draw[prop](0,0)--(40:1.22)node[pos=.65,below]{$r$};
\node[hub]at(0,0){};\node[vert]at(40:1.22){};
\node at(0,-1.75){$x=rn$};
\draw[axisarrow](1.5,0)--(2.4,0)node[midway,above]{$t=\ln r$};
\begin{scope}[xshift=2.9cm]
\draw[prop](0,-.65)--(3,-.65);\draw[prop](0,.65)--(3,.65);
\draw[prop](0,0)ellipse(.24 and .65);\draw[prop](3,0)ellipse(.24 and .65);
\foreach \a in {.9,1.9}{\draw[gray,dashed](\a,0)ellipse(.24 and .65);}
\draw[axisarrow](.05,-.98)--(2.85,-.98)node[right]{$t$};
\node at(1.5,1.0){$S^3\times\mathbb R$};
\node[vert]at(.9,.47){};\node[vert]at(1.9,-.47){};
\draw[prop](.9,.47)to[bend left=18]node[midway,above right]{$K$}(1.9,-.47);
\end{scope}
\end{tikzpicture}}
\caption{Radial geometry of the wheel period, from slices centered on the hub to the cylinder. The circles symbolize angular sections $S^3$. Reflection acts on the angular coordinates while $t$ is unchanged. Vector drawing prepared with ChatGPT-assisted TikZ code.}
\label{fig:cylinder}
\end{figure}
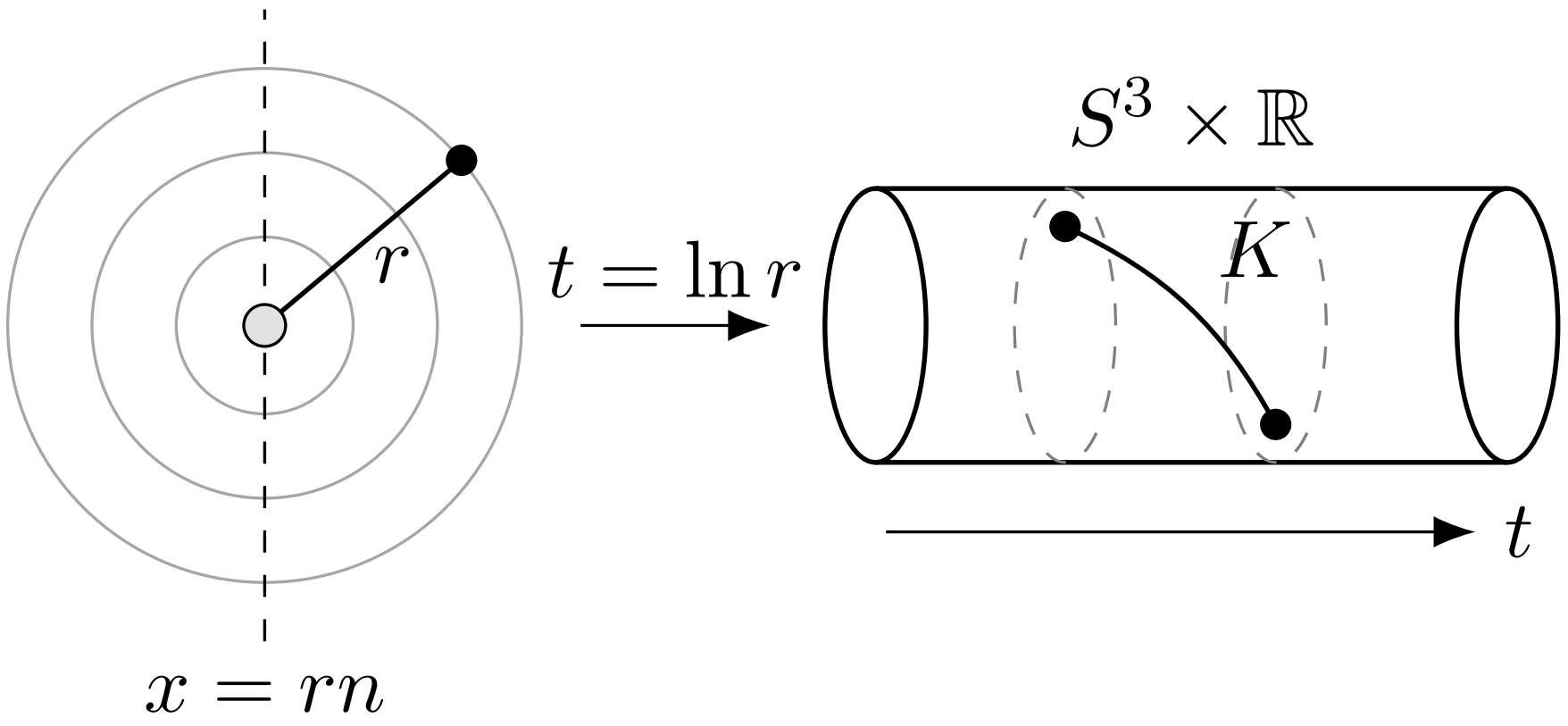

Place the hub of the massless wheel at the origin in four dimensions. The period is the integral of
\begin{equation}
 \prod_{j=1}^L\frac{\dd^4x_j/\pi^2}{|x_j|^2|x_j-x_{j+1}|^2},
 \qquad x_{L+1}=x_1,
 \label{eq:wheelint}
\end{equation}
per unit common logarithmic scale $\ln r^2$. This normalization agrees with Eq.~\eqref{eq:wheelperiod}. Put $x_j=e^{t_j}n_j$ with $n_j\in S^3$. Since
\begin{align}
 |x_i-x_j|^2&=2e^{t_i+t_j}
 [\cosh(t_i-t_j)-n_i\cdot n_j],\\
 \dd^4x_j&=e^{4t_j}\dd t_j\dd\Omega_j,
\end{align}
the radial factors cancel against the spoke and rim denominators. Thus the integrand becomes a product around the rim of the kernel
\begin{equation}
 K(t,n\cdot n')=\frac1{2(\cosh t-n\cdot n')}.
 \label{eq:kernel}
\end{equation}
One can fix one rim logarithmic radius, say $t_L=0$, by dividing by the volume of the common dilation. The scale quotient is then the trace per unit logarithmic radial length, with a factor $1/2$ because $\ln r^2=2t$. Figure~\ref{fig:cylinder} illustrates the geometry. Let
\begin{equation}
 \mathcal K=(-\partial_t^2-\Delta_{S^3}+1)^{-1}
\end{equation}
on $L^2(\mathbb R\times S^3)$. For the spherical harmonics of degree $\ell$, set $m=\ell+1$. The corresponding denominator is $k^2+m^2$ at radial momentum $k$.

\begin{lemma}[Reflection multiplicities]\label{lem:harmonics}
The dimensions of the spaces of degree-$\ell$ harmonics on $S^3$ with even and odd reflection parity are
\begin{equation}
 D_m^+=\tfrac12(m^2+m),\qquad
 D_m^-=\tfrac12(m^2-m),\quad m=\ell+1.
 \label{eq:deg}
\end{equation}
\end{lemma}
\begin{proof}
Let $\mathcal P_\ell$ be the homogeneous polynomials of degree $\ell$ on $\mathbb R^4$. The harmonic decomposition is $\mathcal P_\ell=\mathcal H_\ell\oplus r^2\mathcal P_{\ell-2}$, with $\mathcal P_j=0$ for $j<0$ \cite{Axler}. Since $r^2$ is even, both summands are invariant under reflection. The dimension difference is
$\binom{\ell+3}{3}-\binom{\ell+1}{3}=(\ell+1)^2$.
The reflection trace on polynomials has generating function $[(1-v)^3(1+v)]^{-1}$: powers of the three tangential coordinates have positive parity, while powers of the normal coordinate alternate. Removing the second summand gives
\begin{equation}
 \sum_{\ell\ge0}\Tr(R|_{\mathcal H_\ell})v^\ell
 =\frac{1-v^2}{(1-v)^3(1+v)}=\frac1{(1-v)^2}.
\end{equation}
Thus $D_m^++D_m^-=m^2$ and $D_m^+-D_m^-=m$, yielding Eq.~\eqref{eq:deg}.
\end{proof}

\begin{theorem}[Wheel parity projections]\label{thm:periods}
For the mathematical wheel family $L\ge3$ (with $L=3,4$ in our selected quartic class), projection of the radial trace in Eq.~\eqref{eq:wheelint} onto even or odd reflection parity yields
\begin{equation}
 P_\pm(W_L)=\frac{C_L}{2}
 [\zeta(2L-3)\pm\zeta(2L-2)].
 \label{eq:projperiod}
\end{equation}
Both components are positive and their sum is the conventional period.
\end{theorem}
\begin{proof}
We first connect the spectral projection to the fold of Sec.~\ref{sec:fold}. A Cartesian reflection of $x_j$ induces the same reflection of $n_j$. The spokes at the hub supply reflection-invariant radial factors. On the hemisphere, the rim operators acting on the folded angular fields have kernels
\begin{equation}
 K^H_\pm(t;n,n')=K(t,n\cdot n')\pm K(t,n\cdot Rn').
 \label{eq:hemikernel}
\end{equation}
These are the restrictions of the full angular operator to the two orthogonal parity spaces, transported isometrically to the hemisphere, by precisely the transformation of Eq.~\eqref{eq:fold}. In the scalar period integral the external momentum-independent factors have been removed; the even spoke leaves a reflection-invariant multiplication at each rim vertex. Consequently the two adjacent rim sectors agree. The trace therefore splits into a common even and a common odd rim sector. We calculate their common normalization directly. For the measure $\dd\sigma=\dd\Omega/(2\pi^2)$, the addition theorem for degree-$\ell$ harmonics gives a reproducing kernel $m C_\ell^1(n\cdot n')$, where $C_\ell^1$ is a Gegenbauer polynomial \cite{Axler,Olver}. The use of this angular expansion in multiloop integrals follows the Gegenbauer polynomial technique \cite{ChetyrkinGegenbauer}. For $t\ne0$ the generating function of those polynomials gives
\begin{equation}
 K(t,n\cdot n')=\sum_{\ell\ge0}
 e^{-(\ell+1)|t|} C_\ell^1(n\cdot n').
\end{equation}
Therefore the radial Fourier multiplier of $K$ on degree $\ell$ with measure $\dd\sigma$ is $2/(k^2+m^2)$, since the angular multiplier is $e^{-m|t|}/m$. The wheel measure $\dd\Omega/\pi^2=2\dd\sigma$ doubles this to $4/(k^2+m^2)$. Reflection commutes with the angular Laplacian and with $\mathcal K$, so the projectors $\Pi_\pm=(1\pm R)/2$ give
\begin{equation}
 P_\pm(W_L)=\frac{4^L}{2}\sum_{m\ge1}D_m^\pm
 \int_{\mathbb R}\frac{\dd k}{2\pi}(k^2+m^2)^{-L}.
 \label{eq:periodtrace}
\end{equation}
For a direct justification of the trace per unit logarithmic radial length, fix $t_L=0$. At fixed adjacent radial differences the angular operators share the spherical harmonic eigenbasis. Except on sets of coincident radial coordinates of measure zero their product is trace class \cite{SimonTrace}. For each angular degree the radial integral is the $L$-fold convolution at zero of $2e^{-m|t|}/m$; its Fourier integral equals the one in Eq.~\eqref{eq:periodtrace}, including the common factors. The projected angular traces are sums of nonnegative eigenvalue products, so the Tonelli theorem permits the remaining integrations and sum \cite{Folland,ReedSimon}. The resulting angular series behaves as $\sum_m m^{3-2L}$ and converges for $L\ge3$.
With $k=mv$, the beta-function integral is
\begin{equation}
 \int_{\mathbb R}\frac{\dd k}{2\pi}(k^2+m^2)^{-L}
 =\frac{\Gamma(L-\tfrac12)}{2\sqrt\pi\,\Gamma(L)}
 m^{1-2L}.
\end{equation}
The duplication identity for $\Gamma$ reduces the combined prefactor in Eq.~\eqref{eq:periodtrace} to $C_L$ \cite{Olver}. Substituting Eq.~\eqref{eq:deg} gives Eq.~\eqref{eq:projperiod}. Positivity follows from $D_m^\pm\ge0$ and the presence of positive multiplicities in each sector, and their sum gives $P(W_L)$.
\end{proof}

The construction gives spectral contributions to the conventional bulk wheel period. The projection is performed after reducing to the four-dimensional primitive period, so no separate half-space counterterms enter this definition.

\subsection{Reduction of the operator norm in the odd sector}
The positive operator $\mathcal K$ has spectral multipliers $(k^2+m^2)^{-1}$. Equation~\eqref{eq:deg} shows that the even sector starts at $m=1$, while the odd sector starts at $m=2$. The spectral theorem gives \cite{ReedSimon}
\begin{equation}
 \|\mathcal K_-\|=\tfrac14,\qquad \|\mathcal K_+\|=1.
 \label{eq:gap}
\end{equation}
The slowest radial exponential changes from $e^{-|t|}$ to $e^{-2|t|}$. Its length in the dimensionless radial logarithm is reduced from one to one-half. This reduction concerns the radial kernel in the period integral. The physical bulk correlation length retains its critical divergence.
\begin{figure}[t]
\centering
\begin{tikzpicture}
\begin{axis}[width=.66\columnwidth,height=4.4cm,xmin=.65,xmax=5.4,ymin=0,ymax=1.1,xtick={1,2,3,4,5},xlabel={angular mode $m$},ylabel={$m^{-2}$},axis lines=left,legend style={font=\scriptsize,at={(.98,.98)},anchor=north east,draw=none},tick label style={font=\scriptsize},label style={font=\small}]
\addplot[ycomb,mark=*,color=black,mark options={fill=black,draw=black},line width=.7pt]coordinates{(1,1)(2,.25)(3,.111111)(4,.0625)(5,.04)};
\addlegendentry{even}
\addplot[only marks,mark=square*,color=gray,mark options={fill=gray,draw=gray},mark size=2.5pt]coordinates{(2,.25)(3,.111111)(4,.0625)(5,.04)};
\addlegendentry{odd}
\end{axis}
\end{tikzpicture}
\caption{At zero radial momentum the maximum cylinder eigenvalue in the even sector is four times that in the odd sector. The odd spectrum starts at $m=2$. Plot prepared with ChatGPT-assisted PGFPlots code.}
\label{fig:spectrum}
\end{figure}
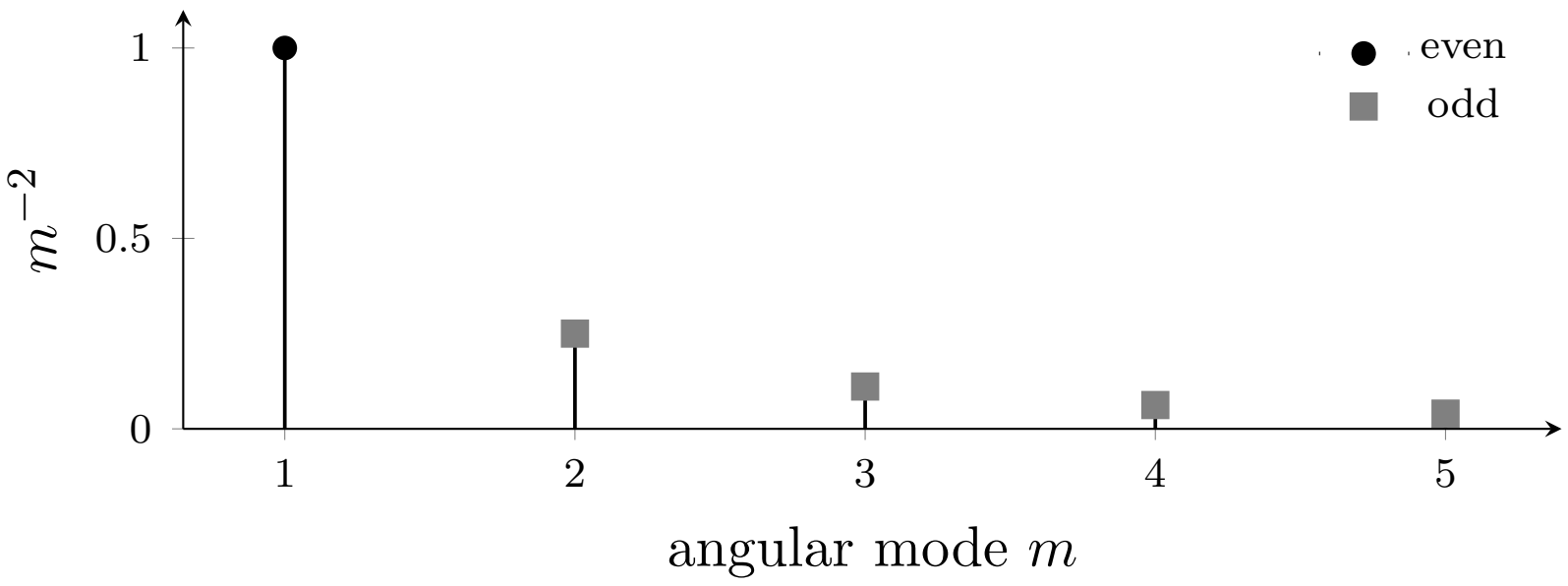
Moreover, $0<P_-(W_L)<P_+(W_L)<P(W_L)$, since the difference of the first two components is $C_L\zeta(2L-2)>0$. These inequalities will select a sector in the finite coupling prescription below.

\section{Our proposal: Geometric finite renormalization}
\label{sec:rg}
\subsection{The usual RG functions}
The MS beta function and anomalous dimensions are defined at fixed bare parameters,
\begin{align}
 \beta_g&=\mu\frac{\dd g}{\dd\mu}\bigg|_0=g[-\e+B(g)],\\
 \gamma_\phi&=\tfrac12\mu\frac{\dd\ln Z_\phi}{\dd\mu}\bigg|_0,\quad
 \gamma_{m^2}=-\beta_g\partial_g\ln Z_{m^2}.
\end{align}
In our normalization \cite{KP} (their dimensional parameter is half of our $\e$),
\begin{align}
 B(g)&=3g-\tfrac{17}{3}g^2+
    [\tfrac{145}{8}+12\zeta(3)]g^3+\cdots,\\
 \gamma_\phi(g)&=\tfrac{g^2}{12}-\tfrac{g^3}{16}+\cdots,\\
 \gamma_{m^2}(g)&=g-\tfrac56g^2+\tfrac72g^3+\cdots .
\end{align}
The complete series through six loops are included in the accompanying reconstruction code \cite{Reproducibility}. At the Wilson--Fisher fixed point, $B(g_*)=\e$ and $g_*=\e/3+17\e^2/81+O(\e^3)$. The critical exponents are
\begin{equation}
 \eta=2\gamma_\phi(g_*),\quad
 \nu^{-1}=2-\gamma_{m^2}(g_*),\quad
 \omega=g_*B'(g_*).
 \label{eq:exponents}
\end{equation}

\subsection{The geometric prescription and admissibility}
We use the parity projections of primitive periods to specify a finite coupling redefinition. Let $S$ denote one of the three prescribed, unweighted parity choices $\{-\}$, $\{+\}$, $\{+,-\}$, with $P_S=\sum_{s\in S}P_s$. The scalar beta-function factors for the two wheels are $+2$ and $-6$ in the normalization of Ref.~\cite[Appendix B and Table VI]{KP}. The full primitive contributions at these orders are $12\zeta(3)$ and $-120\zeta(5)$, respectively. Indeed the external-leg labeling counts of $W_3$ and $W_4$ are $4!/24=1$ and $4!/8=3$, respectively; the primitive residue has a common factor of $2$ and the alternating graph sign. We define
\begin{align}
 d_3^S&=2P_S(W_3),\qquad d_4^S=-6P_S(W_4),\\
 Q_S(u)&=3u+d_3^S u^3+d_4^S u^4.
 \label{eq:Q}
\end{align}
This is our prescription for the finite coupling redefinition: retain the ordinary one-loop normalization and use only the selected primitive residues as the higher target coefficients. The two-loop order is absent from this class by Lemma~\ref{lem:class}. The complete beta function, including the two-loop term, will enter the coupling transformation. Setting $z=3u$ gives the associated fixed-point coordinate map
\begin{align}
 E_S(z)&=Q_S(z/3)=z+A_Sz^3-B_Sz^4,\label{eq:Emap}\\
 A_S&=d_3^S/27,\qquad B_S=-d_4^S/81.
\end{align}
The endpoint condition in the resummation is $\e=2$, and this motivates requiring a locally analytic inverse, positive for $\e>0$, on $0\le\e\le2$.

\begin{theorem}[Selection among parity sectors]\label{thm:selection}
For the three candidate targets in Eq.~\eqref{eq:Q}, the odd sector is the unique minimum of both positive wheel weights and of the cylinder operator norm. It is also the unique choice for which $E_S$ has a locally analytic inverse on $0\le\e\le2$, positive for $\e>0$, along the branch starting at $z=0$. Its coefficients are
\begin{align}
 d_3&=6[\zeta(3)-\zeta(4)],\\
 d_4&=-60[\zeta(5)-\zeta(6)].
 \label{eq:coeffgeom}
\end{align}
\end{theorem}
\begin{proof}
The weight criterion follows from Theorem~\ref{thm:periods}, while the norm criterion follows from Eq.~\eqref{eq:gap}; the direct sum has norm equal to the larger of the two sector norms. Substitution into Eq.~\eqref{eq:Q} gives Eq.~\eqref{eq:coeffgeom}. For every choice, $A_S,B_S>0$. Table~\ref{tab:sector} lists their values.
To prove the required inequalities without relying on numerical root finding, for $s>1$ put $Z_{s,N}=\sum_{m=1}^N m^{-s}$. The integral test gives
\begin{equation}
 Z_{s,N}+\frac{(N+1)^{1-s}}{s-1}
 \le\zeta(s)\le Z_{s,N}+\frac{N^{1-s}}{s-1}.
 \label{eq:zetabound}
\end{equation}
For $N=100$ these rational bounds give, for the odd map,
\begin{align}
 E_-'(z)&\ge 1-4B_-(2.1)^3>0.4625,\quad 0\le z\le2.1,\\
 E_-(2.1)&>2.0642.
\end{align}
Since $E_-(0)=0$, strict monotonicity and the inverse function theorem give the claimed regular inverse. For the other choices,
$E_S''(z)=6z(A_S-2B_Sz)$, so $E_S'$ first increases and then decreases, with exactly one positive zero. Equation~\eqref{eq:zetabound} yields
\begin{equation}
 \begin{split}
 E_+'(0.7)&<-0.3415,\quad E_{\{+,-\}}'(0.7)<-0.3223,\\
 \max_{z\ge0}E_+(z)&<0.8742,\\
 \max_{z\ge0}E_{\{+,-\}}(z)&<0.8833.
 \end{split}
\end{equation}
For the last two inequalities, the positive critical point lies below $0.7$, and $E_S(z)\le0.7+A_S(0.7)^3$ at that maximum. Hence neither alternative reaches even $\e=1$. This proves the uniqueness within the specified three choices.
\end{proof}
\begin{table}[t]
\caption{Prescribed, unweighted parity choices in the quartic target; regularity refers to $0\le\e\le2$.}
\label{tab:sector}
\centering
\begin{tabular}{|l|c|c|c|}\hline
 Sector & $A_S$ & $B_S$ & Regular?\\\hline
 \rowcolor{cellgray} Odd & 0.0266075 & 0.0145072 & Yes\\
 Even & 0.5076400 & 1.5216821 & No\\
 Complete & 0.5342475 & 1.5361893 & No\\\hline
\end{tabular}
\end{table}
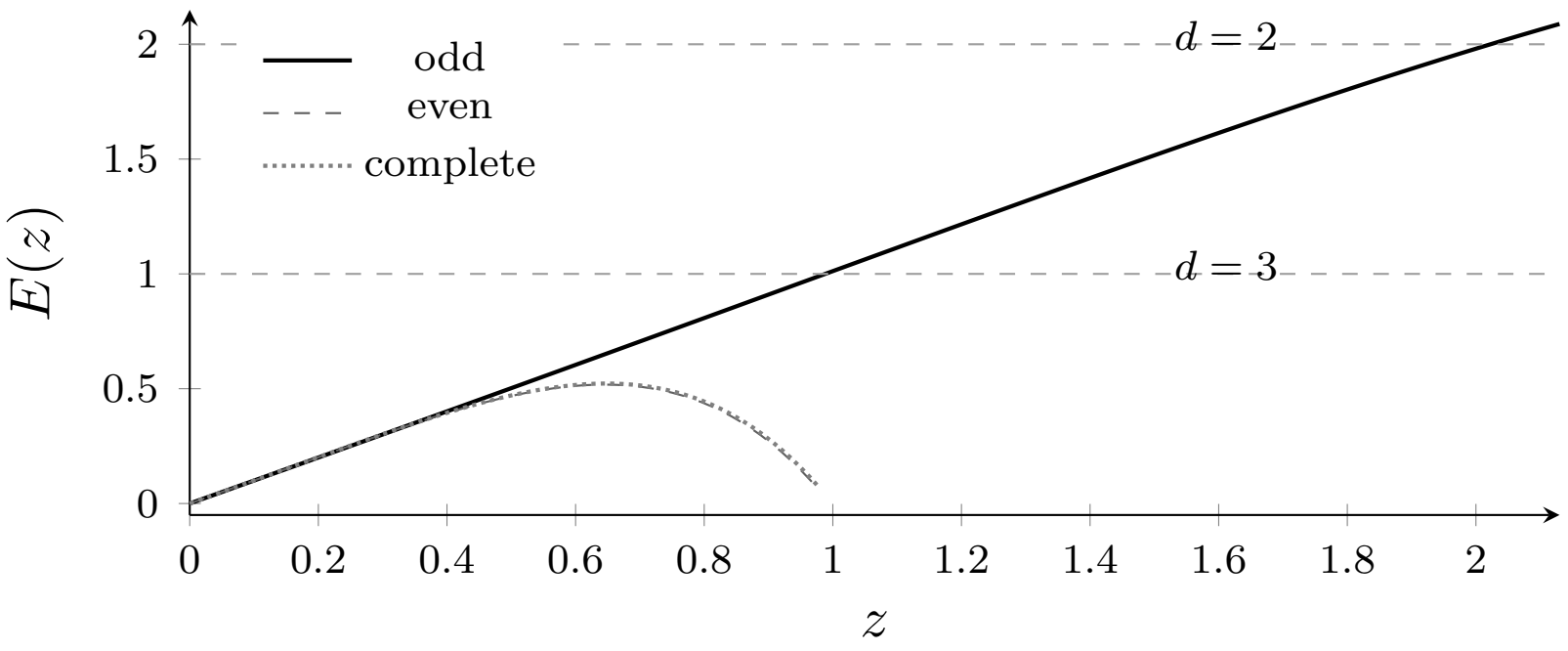
\begin{figure}[t]
\centering
\begin{tikzpicture}
\begin{axis}[width=.66\columnwidth,height=5.0cm,xmin=0,xmax=2.13,ymin=-.05,ymax=2.15,axis lines=left,xlabel={$z$},ylabel={$E(z)$},legend style={font=\scriptsize,at={(.04,.98)},anchor=north west,draw=none},tick label style={font=\scriptsize},label style={font=\small}]
\addplot[black,thick,domain=0:2.13,samples=70]{x+.0266074821*x^3-.0145071801*x^4};\addlegendentry{odd}
\addplot[gray!75!black,dashed,domain=0:.98,samples=65]{x+.5076400304*x^3-1.5216820868*x^4};\addlegendentry{even}
\addplot[gray,densely dotted,thick,domain=0:.98,samples=65]{x+.5342475125*x^3-1.5361892669*x^4};\addlegendentry{complete}
\addplot[forget plot,gray!75,dashed,domain=0:2.13]{1};
\addplot[forget plot,gray!75,dashed,domain=0:2.13]{2};
\node[font=\scriptsize,anchor=west]at(axis cs:1.5,1.04){$d=3$};
\node[font=\scriptsize,anchor=west]at(axis cs:1.5,2.04){$d=2$};
\end{axis}
\end{tikzpicture}
\caption{Real coordinate maps from the three prescribed parity choices. Only the odd map has the required regular inverse through $d=2$. Plot prepared with ChatGPT-assisted PGFPlots code.}
\label{fig:maps}
\end{figure}
The proof uses positive spectral weights and elementary bounds rather than exponent estimates. In the remainder we use $Q=Q_-$, $E=E_-$ and the positive-branch roots $z_1=0.9881587241$, $z_2=2.0226330782$ of $E(z_i)=i$.

\subsection{Construction of the finite renormalization}
The target polynomial determines a transformation of the entire formal perturbation series. A finite renormalization changes the finite parts of the renormalization constants at fixed bare theory, independently of the loop order \cite[Sec.~7.8]{Collins}. See also Ref.~\cite[Secs.~3.1.1 and 3.1.2]{Muta} and Ref.~\cite[Eq.~(2.5)]{IIM}. In particular, the MS variants in Secs.~13.1.2--13.1.3 of Ref.~\cite{Kleinert} use a normalization of the coupling that can be absorbed into the scale. Here the regularization remains dimensional and the coupling is redefined nonlinearly. The following statement gives its relation to the usual RG.

\begin{theorem}[Fixed-point invariance]\label{thm:scheme}
Let $B(g)=\sum_{j\ge1}b_jg^j$ be the MS series with $b_1=3$, and let $Q$ be defined by Eqs.~\eqref{eq:Q} and \eqref{eq:coeffgeom}. There is a unique formal coupling transformation $g=h(u)=u+O(u^2)$ such that
\begin{equation}
 B(h(u))=Q(u).
 \label{eq:Bh}
\end{equation}
Without extra finite field or mass rescaling, the transformed RG functions satisfy
\begin{align}
 \beta_u(u)&=\frac{h(u)}{h'(u)}[-\e+Q(u)],\label{eq:betau}\\
 \overline\gamma_\phi(u)&=\gamma_\phi(h(u)),\\
 \overline\gamma_{m^2}(u)&=\gamma_{m^2}(h(u)).
\end{align}
At the non-Gaussian formal fixed point $\e=Q(u_*)$, the three exponents of Eq.~\eqref{eq:exponents} agree coefficientwise with the usual exponents. Expressed in $z=3u_*$, each exponent series is exactly its ordinary $\e$-series composed with $E(z)$.
\end{theorem}
\begin{proof}
Because $B(0)=Q(0)=0$ and $B'(0)=Q'(0)=3$, the formal inverse exists. More explicitly, let $q_n=[u^n]Q$ and $h_{<n}=u+\sum_{j=2}^{n-1}h_j u^j$. Comparing the coefficient of $u^n$ in Eq.~\eqref{eq:Bh} gives the recursion
\begin{equation}
 h_n=\frac{q_n-[u^n]B(h_{<n})}{3},\quad n\ge2.
 \label{eq:hrec}
\end{equation}
Thus, for example,
\begin{align}
 h_2&=-b_2/3=\tfrac{17}{9},\\
 h_3&=(d_3-2b_2h_2-b_3)/3,\\
 h_4&=[d_4-b_2(2h_3+h_2^2)-3b_3h_2-b_4]/3.
\end{align}
These relations exhibit how the ordinary two-loop and remaining higher-loop contributions enter $h$. The bare coupling is unchanged:
\begin{align}
 g_0&=\mu^\e h(u)Z_g(h(u),\e)
     =\mu^\e u\overline Z_g(u,\e),\\
 \overline Z_g(u,\e)&=\frac{h(u)}{u}Z_g(h(u),\e).
\end{align}
The prefactor $h(u)/u$ supplies finite terms in the coupling renormalization. The usual transformation law for the beta function \cite{Collins,Codello} follows by differentiating $g=h(u)$ at fixed bare parameters. With Eq.~\eqref{eq:Bh} this yields Eq.~\eqref{eq:betau}. Composition of the field and mass renormalization constants with $h$ and the same chain rule give the two anomalous dimensions.

At the non-Gaussian fixed point, $g_*=h(u_*)$, and the two anomalous dimensions coincide with their MS values there. For the correction-to-scaling exponent, differentiation at the root of $-\e+Q$ yields
\begin{equation}
 \beta_u'(u_*)=\frac{h(u_*)}{h'(u_*)}Q'(u_*)
             =h(u_*)B'(h(u_*))=\omega.
\end{equation}
The second equality follows from differentiating Eq.~\eqref{eq:Bh}. Since $\e=Q(u_*)=E(z)$, the coefficientwise composition assertion follows.
\end{proof}
Equation~\eqref{eq:betau} retains the prefactor $h/h'$ and hence the full RG information. The polynomial target is used as a formal prescription, with a separate regular inverse for the finite-order resummation. The proof establishes invariance of the formal fixed-point exponents; convergence of the all-orders coupling redefinition is a separate question. The difference between estimates appears at truncation and resummation. Figure~\ref{fig:rgflow} illustrates the conjugate flows using the three-loop MS polynomial and the geometric target; the numerical estimates below use all six-loop information.
\input{fig_rg_flow.tex}

\section{Large-order behavior}
\label{sec:large}
A coordinate change intended for an asymptotic perturbation series should preserve its leading factorial scale. We use the conventional instanton asymptotics for exponent series \cite{Lipatov,Brezin,Kleinert,KP,Shapoval},
\begin{equation}
 f_k=C(-a)^k k! k^p
 \left(1+\frac{s_1}{k}+O(k^{-2})\right).
 \label{eq:large}
\end{equation}
Here $a=1/3$ for the Ising model. For the raw $\e$ series of $\eta$, $\nu^{-1}$ and $\omega$, the powers $p$ are $7/2$, $9/2$ and $11/2$. The cubic and quartic map in Eq.~\eqref{eq:Emap} has unit linear coefficient and vanishing quadratic coefficient. The following result isolates the mathematical role of those two facts.

\begin{theorem}[Factorial asymptotics]\label{thm:asymp}
Let $f(x)=\sum_{k\ge0}f_kx^k$ be a formal series with coefficients satisfying Eq.~\eqref{eq:large}, where $C\ne0$, $a>0$, and $p,s_1$ are fixed real constants. For $E(z)=z+e_3z^3+e_4z^4$ with fixed real coefficients, put $\widetilde f=f\circ E$. Then
\begin{equation}
 \widetilde f_k=C(-a)^k k!k^p
 \left[1+\frac{s_1+e_3/a^2}{k}+O(k^{-2})\right].
 \label{eq:largepres}
\end{equation}
In particular, the factorial growth scale, leading power, and amplitude are preserved.
\end{theorem}
\begin{proof}
The multinomial theorem gives
\begin{equation}
 \widetilde f_k=\sum_{\substack{m,r\ge0\\j=k-2m-3r\ge m+r}}
 f_j\frac{j!}{m!r!(j-m-r)!}e_3^me_4^r.
 \label{eq:multinom}
\end{equation}
The first terms are $f_k$, $(k-2)e_3 f_{k-2}$ and $(k-3)e_4f_{k-3}$. Relative to $f_k$, the second has the factor $e_3/(a^2 k)+O(k^{-2})$, and the third is of relative order $k^{-2}$. To control the remaining terms, $j\ge k/4$ in Eq.~\eqref{eq:multinom}. Dividing by $C(-a)^k k!k^p$, the absolute normalized summand is bounded, up to a fixed constant, by
\begin{equation}
 \frac{(16|e_3|/(a^2 k))^m}{m!}
 \frac{(64|e_4|/(a^3 k^2))^r}{r!}.
\end{equation}
Summation of the exponential majorant over $m+2r\ge2$ gives $O(k^{-2})$. Thus only the terms $m=r=0$ and $m=1,r=0$ contribute through relative order $k^{-1}$, giving Eq.~\eqref{eq:largepres}.
\end{proof}
For clarity, the bound in the proof uses $j!/k!\le(j+1)^{-(2m+3r)}$ and $j!/(j-m-r)!\le k^{m+r}$, while $(j/k)^p$ is bounded on $[1/4,1]$. This supplies the fixed prefactor in the exponential majorant.

For the geometric map, the cubic correction changes the first subleading coefficient by $e_3/a^2=2[\zeta(3)-\zeta(4)]\simeq0.23946734$; the quartic correction enters at the next order. Under the stated asymptotic hypothesis, this establishes the consistency of the original leading Borel singularity. The conformal analyticity assumption used in resummation is a separate
input, following the standard treatment of conformal Borel resummation
in Ref.~\cite[Sec.~16.4]{Kleinert}.

\section{Resummation with the two-dimensional endpoint}
\label{sec:resum}
\subsection{Auxiliary series}
Following the use of exact endpoint information in resummation by Guida and Zinn-Justin \cite{Guida}, we impose the two-dimensional Ising values $\eta\big|_{d=2}=1/4$ and $\nu\big|_{d=2}=1$ \cite{onsager,Yang,Cardy}. Kompaniets and Panzer discuss this possibility and use unconstrained approximants in their six-loop analysis \cite{KP}. The correction-to-scaling exponent is associated with an irrelevant RG eigenvalue \cite{Wegner}. We use $\omega\big|_{d=2}=2$ as the continuation convention for the scalar irrelevant branch of the Ising conformal field theory (CFT) \cite{Cardy,CaselleIrrelevant}. A different slope, $7/4$, occurs for the zero-momentum coupling in the two-dimensional massive scheme with nonanalytic corrections \cite[Eq.~(21)]{CalabreseNonanalytic}. Section~\ref{sec:unc} tests the effect of imposing that alternative value, separately from our primary prescription. To separate leading low-order powers and improve conditioning of the thermal exponent, we use
\begin{equation}
 q=\frac{\eta}{\e^2},\quad Y=\frac1\nu,\quad
 U=\frac{\e}{2-Y},\quad V=\ln\frac{\omega}{\e}.
 \label{eq:aux}
\end{equation}
Their limits at $\e=0$ are $(1/54,2,3,0)$; the two-dimensional values are $(1/16,1,2,0)$. The two thermal series describe the same exact observable, $Y=2-\e/U$. At finite order we average the two estimates of $Y$:
\begin{equation}
 \eta_R=\e^2q_R,\quad
 \nu_R=\frac{2}{Y_R+2-\e/U_R},\quad
 \omega_R=\e\exp(V_R).
 \label{eq:recover}
\end{equation}
This is a finite-order representation of a single thermal observable through two related auxiliary series.

For each auxiliary function $f$, compose with $E$ and subtract the linear interpolation of the endpoints in the $z$ coordinate:
\begin{equation}
 f(E(z))=f(0)+s z+z(z_2-z)H(z),\quad
 s=\frac{f(2)-f(0)}{z_2}.
 \label{eq:H}
\end{equation}
Write $H(z)=\sum h_jz^j$. The available coefficients follow by formal division, beginning with $h_0=([z]f(E(z))-s)/z_2$ and $h_j=([z^{j+1}]f(E(z))+h_{j-1})/z_2$. This uses only the available perturbative data. At six loops the four numbers of $H$ coefficients are $(4,6,5,5)$.

\subsection{Borel--Leroy conformal mapping}
Division by a power of $\e$ shifts the index and hence the leading large-order power. For a series with nonzero constant, inversion or logarithm preserves the leading factorial power up to an amplitude. To see this, for the relevant powers $p>0$ the factorial convolution obeys
\begin{equation}
 \sum_{j=1}^{n-1}\frac{j!(n-j)!\,j^p(n-j)^p}{n!\,n^p}
 =O(n^{-1}).
 \label{eq:convbound}
\end{equation}
By symmetry take $j\le n/2$. The fraction is bounded by $j^p/\binom{n}{j}$; the finitely many terms with $j<J$ are $O(n^{-1})$, while the remaining sum is $O(n^{p+1-J})$ for any fixed integer $J>p+2$. If $f_0\ne0$ and $v=1/f$, the recursion $v_n=-f_0^{-1}\sum_{j=1}^n f_jv_{n-j}$ then bounds $|v_n|$ inductively by a constant times $a^nn!n^p$ and gives $v_n=-f_n/f_0^2+O(a^nn!n^{p-1})$. The identity $(\ln f)'=f'v$ gives $(\ln f)_n=f_n/f_0+O(a^nn!n^{p-1})$ by the same estimate, for the formal logarithm expanded at a positive $f_0$. The division by $z$ in Eq.~\eqref{eq:H} adds one further unit. The expected powers $p_H$ for the four channels are thus $(13/2,11/2,13/2,15/2)$. We use the Borel--Leroy index $b=p_H+1/2$, giving $(7,6,7,8)$. The Borel coefficients then behave at large order as $(-1/3)^j j^{-1/2}$.

\begin{figure}[t]
\centering
\resizebox{.70\columnwidth}{!}{%
\begin{tikzpicture}[every node/.style={font=\small}]
\draw[axisarrow](-2.1,0)--(1.45,0)node[right]{$\Re\tau$};
\draw[axisarrow](0,-1.1)--(0,1.25)node[above]{$\Im\tau$};
\draw[line width=1.5pt](-2.03,0)--(-.9,0);
\node[vert,label=below:$-3$]at(-.9,0){};
\node at(0,-1.38){cut Borel plane};
\node[anchor=west]at(-2.05,.36){cut};
\draw[axisarrow](1.82,.15)--(2.62,.15);
\begin{scope}[xshift=4.07cm]
\draw[prop](0,0)circle(1);
\draw[axisarrow](-1.3,0)--(1.35,0)node[right]{$\Re w$};
\draw[axisarrow](0,-1.14)--(0,1.23)node[above]{$\Im w$};
\node[vert,label=below left:$-1$]at(-1,0){};
\node[vert,label=below right:$1$]at(1,0){};
\node at(0,-1.38){unit disk};
\draw[gray,thick](0,0)--(.89,0);
\end{scope}
\end{tikzpicture}}
\caption{Assumed Borel analyticity domain. The leading singularity at $\tau=-3$ is moved to $w=-1$ and the negative cut to the unit circle. The positive integration axis maps to $0\le w<1$. Vector drawing prepared with ChatGPT-assisted TikZ code.}
\label{fig:borelplane}
\end{figure}
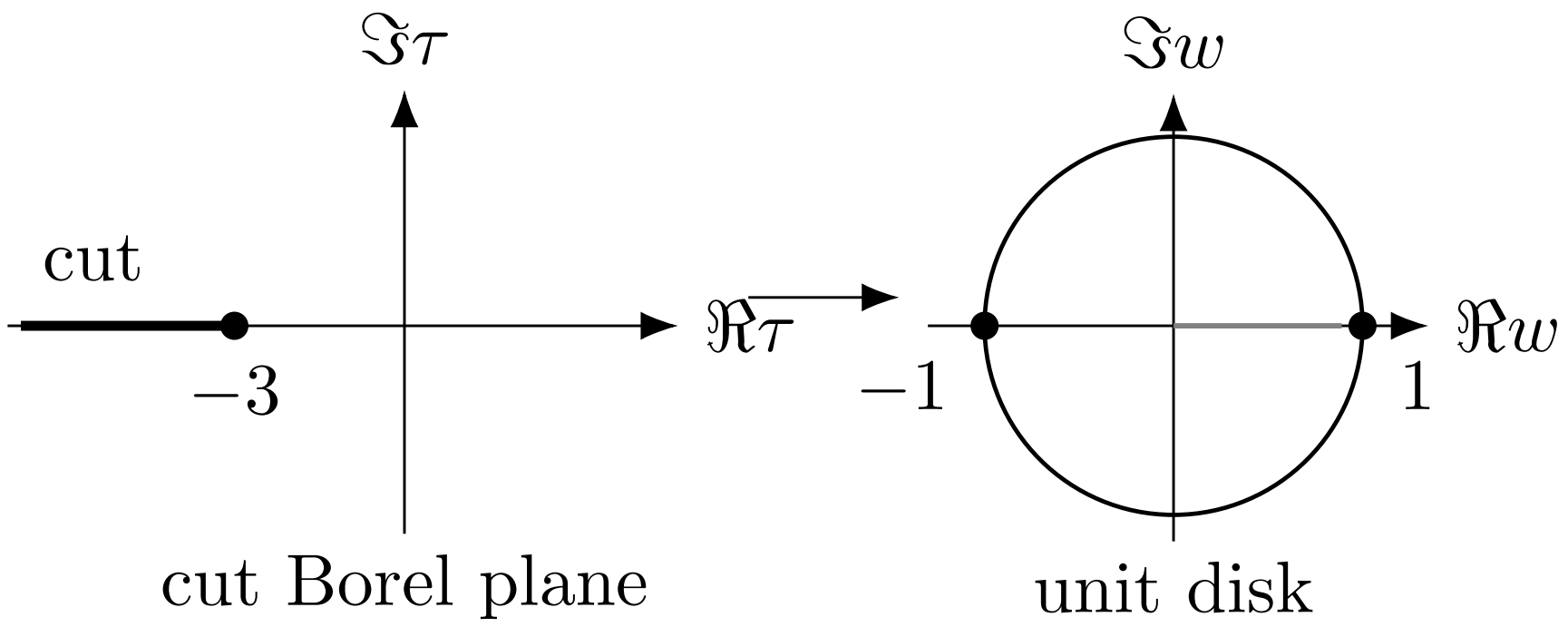

The formal Borel transform and the associated Laplace reconstruction are
\begin{align}
 \B_b(\tau)&=\sum_{j\ge0}\frac{h_j\tau^j}{\Gamma(j+b+1)},\\
 H(z)&=\int_0^\infty\dd t\,e^{-t}t^b\B_b(zt).
\end{align}
As in conventional resummation \cite{LeGuillou,KP,Shapoval}, we employ the cut-plane approximation to Borel analyticity with the leading singularity at $\tau=-3$. The conformal map is
\begin{equation}
 w(\tau)=\frac{\sqrt{1+\tau/3}-1}{\sqrt{1+\tau/3}+1},
 \qquad \tau=\frac{12w}{(1-w)^2}.
 \label{eq:conformal}
\end{equation}
It sends the cut to the unit circle, as illustrated in Fig.~\ref{fig:borelplane}. The relation $1+\tau/3=(1+w)^2/(1-w)^2$ shows that the leading radial inverse square-root behavior becomes proportional to $(1+w)^{-1}$ as $w$ approaches $-1$ from inside the disk. Under the stated large-order hypothesis, Eq.~\eqref{eq:largepres} fixes the Borel radius of convergence and the leading radial singular behavior. The conformal map uses the standard cut-plane assumption.

Let $c_j(\alpha)$ be the Taylor coefficients of $(1-w)^{2\alpha}\B_b(\tau(w))$ at zero. For $n$ available coefficients, use
\begin{equation}
 H_n(z;b,\alpha)=\int_0^\infty \dd t\,
 e^{-t}t^b\frac{\sum_{j=0}^{n-1}c_j(\alpha)w(zt)^j}
 {[1-w(zt)]^{2\alpha}} .
 \label{eq:resumH}
\end{equation}
We select $\alpha$ by minimizing the normalized transformed coefficients, using the available series rather than a three-dimensional target. The contribution of $h_j$ to $c_j$ is $12^j h_j/\Gamma(j+b+1)$. Dividing the residual by the magnitude of this contribution gives
\begin{equation}
 \alpha_*=\arg\min_{-2\le\alpha\le4}
 \frac1{|\mathcal I_n|}\sum_{j\in\mathcal I_n}
 \left[\frac{c_j(\alpha)\Gamma(j+b+1)}
 {12^j |h_j|}\right]^2 ,
 \label{eq:loss}
\end{equation}
where $\mathcal I_n=\{\max(2,n-3),\ldots,n-1\}$. At $n<3$ we set $\alpha=0$. All evaluated denominators are nonzero. The following finite-order statement explains why the prescription preserves both the supplied perturbative data and the imposed endpoints.
\begin{proposition}[Finite Borel approximant]\label{prop:resum}
For $n\ge1$, $b>-1$ and finite real $\alpha$, Eq.~\eqref{eq:resumH} is finite for $z\ge0$. Replacing $H$ by $H_n$ in Eq.~\eqref{eq:H} reproduces the supplied asymptotic expansion coefficients through order $z^n$ and the two endpoint values exactly. For $n\ge3$ with nonzero $h_j$ on $\mathcal I_n$, Eq.~\eqref{eq:loss} attains a global minimum in $[-2,4]$.
\end{proposition}
\begin{proof}
The transformed polynomial has coefficients given explicitly by
\begin{equation}
 c_j(\alpha)=\sum_{k=0}^j
 \frac{12^k h_k}{\Gamma(k+b+1)}
 (-1)^{j-k}\binom{2\alpha-2k}{j-k}.
 \label{eq:cj}
\end{equation}
This follows by expanding $\tau(w)^k=12^kw^k/(1-w)^{2k}$. Equation~\eqref{eq:cj} is polynomial in $\alpha$. Its diagonal term is $12^jh_j/\Gamma(j+b+1)$, which explains the normalization in Eq.~\eqref{eq:loss}. The latter is therefore a continuous polynomial on a compact interval, and its absolute minimum is attained. Stationary points and the endpoints give the minimum (if the polynomial is constant, every point is a minimizer).

For $z,t\ge0$, $0\le w(zt)<1$ and $(1-w)^{-1}=(1+\sqrt{1+zt/3})/2$. Hence the integrand grows at most as a fixed power of $1+t$ times $e^{-t}t^b$, which gives convergence. The construction of $c_j$ ensures that the reconstructed Borel expression equals $\sum_{k=0}^{n-1} h_k\tau^k/\Gamma(k+b+1)+O(\tau^n)$ at zero. Integrating each of these Taylor terms gives $h_kz^k$ by the gamma integral. For the remainder, split the integration at $t=\delta/z$ for fixed small $\delta>0$: the local Taylor remainder is bounded by a constant times $(zt)^n$, while the rest is exponentially small as $z\downarrow0$. Thus $H_n(z)=\sum_{k=0}^{n-1}h_kz^k+O(z^n)$. The factor $z(z_2-z)$ in Eq.~\eqref{eq:H} gives the supplied coefficients through $z^n$ and enforces both endpoints.
\end{proof}
 The six-loop values of $\alpha$ for $(q,Y,U,V)$ are $(-0.340140,-0.237610,-1.549314,-1.027759)$. We evaluate Eq.~\eqref{eq:resumH} by generalized Gauss--Laguerre quadrature \cite[Sec.~3.5]{Olver}; 48, 96, 192 and 256 nodes agree at the displayed precision. The minimization uses the available series coefficients and the imposed endpoint values.

\section{Numerical results for the short-range Ising model}
\label{sec:results}
\subsection{Order-by-order calculation}
ChatGPT (including \mbox{GPT-6.2}) assisted with the development and checking of analytical steps, computational implementation, and numerical validation described in the AI Use Disclosure. A separate numerical implementation, sharing the published input coefficients but using Lagrange inversion, high-precision arithmetic, stationary-root isolation and direct Borel quadrature, reproduced the reported central estimates at the displayed precision. The six-loop input is obtained from the MS RG functions \cite{KP}. We evaluate the exponent series by first setting $B(g)=gD(g)$, $D(0)=3$. The formal Lagrange inversion formula \cite{Flajolet} for $B(g_*)=\e$ reads
\begin{equation}
 [\e^k]F(g_*)=\frac1k[g^{k-1}]F'(g)D(g)^{-k},\quad k\ge1.
 \label{eq:lagrange}
\end{equation}
For instance, the left-hand side is the formal residue of $F(g_*)\e^{-k-1}\dd\e$. Substitution $\e=B(g)$ and integration by parts in the formal residue give the right-hand side. Applying Eq.~\eqref{eq:lagrange} to the functions in Eq.~\eqref{eq:exponents} yields Table~\ref{tab:coeff}. We then construct the auxiliary series and apply Eqs.~\eqref{eq:H}--\eqref{eq:loss} at the relevant order. The first two orders yield $\eta=\e^2/54+O(\e^3)$, $\nu=1/2+\e/12+7\e^2/162+O(\e^3)$, and $\omega=\e-17\e^2/27+O(\e^3)$.

\begin{table}[t]
\caption{Expansion coefficients. $q_k$ belongs to $\eta/\e^2$; $Y_k$ and $\omega_k$ belong to $1/\nu$ and $\omega$. Numbers are rounded here; the code uses the reconstructed six-loop coefficients. A dash indicates an unavailable term.}
\label{tab:coeff}
\centering
\begin{tabular}{|c|r|r|r|}\hline
 $k$ & $q_k$ & $Y_k$ & $\omega_k$\\\hline
 0&0.018518519&2&0\\
 1&0.018689986&$-0.333333333$&1\\
 2&$-0.008328770$&$-0.117283951$&$-0.629629630$\\
 3&0.025656451&0.124527406&1.618220677\\
 4&$-0.081272643$&$-0.306849542$&$-5.235135970$\\
 5&---&0.951240307&20.749836407\\
 \rowcolor{cellgray}6&---&$-3.572582081$&$-93.111285629$\\\hline
\end{tabular}
\end{table}
The unresummed six-loop polynomials for $(\eta,\nu,\omega)$ give $(-0.0267365,\allowbreak1.2906785,\allowbreak-75.6079941)$ at $\e=1$, when $\nu$ itself is expanded before truncation. Composition of the raw exponent series with the geometric coordinate and truncation at equal order yields $(-0.0230499,\allowbreak1.2497788,\allowbreak-70.6613484)$. The raw polynomials illustrate the effect of the coordinate at finite order and the importance of resummation for extracting physical estimates. Table~\ref{tab:orders} reports estimates from orders three to six; the first two orders have too few coefficients for the same endpoint-constrained minimization protocol. The sequence, shown in Fig.~\ref{fig:loop}, exhibits the characteristic order dependence of an asymptotic calculation.

\begin{table}[t]
\caption{Resummed central estimates using the geometric map
defined in Eq.~\eqref{eq:Emap}. The last row uses the same
resummation method without the geometric map. Extra digits
are retained for numerical reproducibility; uncertainty
scales are given separately.}
\label{tab:orders}
\centering
\begin{tabular}{|l|c|c|c|}\hline
 Loops & $\eta$ & $\nu$ & $\omega$\\\hline
 3&0.03846189&0.62693824&0.92629810\\
 4&0.03619775&0.63029732&0.83412965\\
 5&0.03685947&0.62968114&0.85149210\\
 \rowcolor{cellgray}6&0.03629757&0.62997450&0.83008122\\\hline
 6 (without geometric map)&0.03651374&0.63054468&0.83194106\\\hline
\end{tabular}
\end{table}
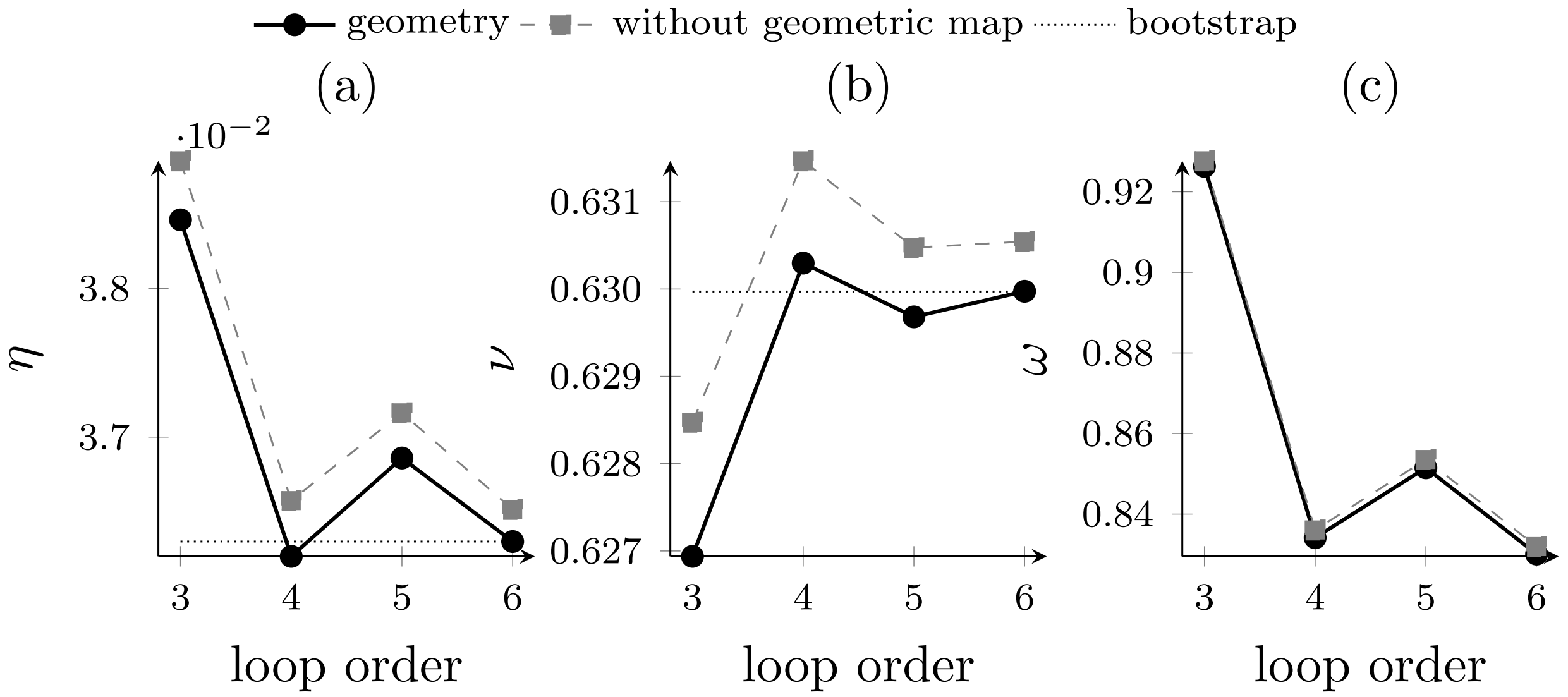
\begin{figure}[t]
\centering
\resizebox{\linewidth}{!}{%
\begin{tikzpicture}
\begin{axis}[name=eta,width=.265\textwidth,height=4.5cm,xmin=2.8,xmax=6.2,xtick={3,4,5,6},xlabel={loop order},ylabel={$\eta$},title={\small (a)},axis lines=left,tick label style={font=\scriptsize},label style={font=\small},legend style={font=\scriptsize,at={(1.65,1.25)},anchor=south,legend columns=3,draw=none}]
\addplot[black,mark=*,thick]coordinates{(3,.038461885973)(4,.036197745617)(5,.036859473921)(6,.036297567592)};\addlegendentry{geometry}
\addplot[gray,dashed,mark=square*]coordinates{(3,.03885888203)(4,.03657279557)(5,.037163453811)(6,.0365137391)};\addlegendentry{without geometric map}
\addplot[black,densely dotted,domain=3:6]{.036297612};\addlegendentry{bootstrap}
\end{axis}
\begin{axis}[name=nu,at={(eta.east)},anchor=west,xshift=1.0cm,width=.265\textwidth,height=4.5cm,xmin=2.8,xmax=6.2,xtick={3,4,5,6},xlabel={loop order},ylabel={$\nu$},ytick={.627,.628,.629,.630,.631},scaled y ticks=false,yticklabel style={/pgf/number format/fixed,/pgf/number format/precision=3,/pgf/number format/fixed zerofill},title={\small (b)},axis lines=left,tick label style={font=\scriptsize},label style={font=\small}]
\addplot[black,mark=*,thick]coordinates{(3,.626938244495)(4,.630297317438)(5,.629681139458)(6,.629974496257)};
\addplot[gray,dashed,mark=square*]coordinates{(3,.628474547646)(4,.631468547417)(5,.630474745639)(6,.630544683752)};
\addplot[black,densely dotted,domain=3:6]{.62997097};
\end{axis}
\begin{axis}[at={(nu.east)},anchor=west,xshift=1.0cm,width=.265\textwidth,height=4.5cm,xmin=2.8,xmax=6.2,xtick={3,4,5,6},xlabel={loop order},ylabel={$\omega$},title={\small (c)},axis lines=left,tick label style={font=\scriptsize},label style={font=\small}]
\addplot[black,mark=*,thick]coordinates{(3,.926298102525)(4,.834129645703)(5,.851492095186)(6,.830081218653)};
\addplot[gray,dashed,mark=square*]coordinates{(3,.927675911941)(4,.836062305435)(5,.85355426881)(6,.831941056765)};
\addplot[black,densely dotted,domain=3:6]{.82951};
\end{axis}
\end{tikzpicture}}
\caption{Central estimates with and without the geometric coordinate. Both use the same endpoints and normalized-coefficient minimization protocol; $\alpha$ is recomputed using known coefficients at each order. Dotted horizontal reference lines denote the conformal bootstrap values \cite{Chang,Reehorst}. Plot prepared with ChatGPT-assisted PGFPlots code.}
\label{fig:loop}
\end{figure}

\subsection{Isolating the geometric contribution}
To identify the role of the geometric coordinate within the resummation, we hold the imposed endpoint values and Borel--Leroy powers fixed. Let $\alpha_0$ be the vector of four parameters minimizing Eq.~\eqref{eq:loss} in the identity coordinate and $\alpha_1$ the corresponding vector minimizing it in the geometric coordinate. Table~\ref{tab:ablation} reports the four combinations of map and parameter choice, yielding a direct diagnostic of the geometric part of our prescription. The minimized residuals in the four channels $(q,Y,U,V)$ are $(0.045944,0.013204,0.004544,0.041335)$ in the identity coordinate and $(0.037327,0.004231,0.004507,0.041441)$ in the geometric coordinate. The changes depend on the individual auxiliary series; the spectral selection provides a criterion for the coordinate, while minimizing the normalized transformed coefficients determines the resummation parameters.
\begin{table}[t]
\caption{Controlled six-loop coordinate comparison. The same resummation parameters are held fixed within each pair. The bootstrap value is used only in assessing the output of these calculations.}
\label{tab:ablation}
\centering
\begin{tabular}{|l|c|c|c|c|}\hline
 Coordinate & Parameters & $\eta$ & $\nu$ & $\omega$\\\hline
 Identity & $\alpha_0$ &0.0365137391&0.6305446838&0.8319410568\\
 Geometric & $\alpha_0$ &0.0362701191&0.6300446606&0.8300254567\\\hline
 Identity & $\alpha_1$ &0.0365451893&0.6305899495&0.8319975159\\
 \rowcolor{cellgray} Geometric & $\alpha_1$ &0.0362975676&0.6299744963&0.8300812187\\\hline
 Bootstrap & --- &0.036297612&0.62997097&0.82951\\\hline
\end{tabular}
\end{table}

\subsection{Central estimates and uncertainty diagnostics}
\label{sec:unc}
The reference bootstrap values are $\eta=0.036297612(48)$ and $\nu=0.62997097(12)$ \cite{Chang}, and $\omega=0.82951(61)$ \cite{Reehorst}. Table~\ref{tab:comparison} collects our six-loop estimates, published perturbative estimates, and the bootstrap values. The extra central digits serve reproducibility; the quoted scales give the estimated precision.

\begin{table}[t]
\caption{Central values and uncertainty scales for the three-dimensional Ising universality class. The original six-loop estimates of Ref.~\cite{KP} and the values from Tables III and IV of Ref.~\cite{Shapoval} are shown. For the higher-order results of that work, $\eta$ is evaluated at eight loops, while $\nu$ and $\omega$ are evaluated at seven loops. The $\omega$ entry for Method I uses the default initialization; the alternative initialization gives $0.8220(52)$. The geometric uncertainty scales follow the empirical prescription in this section. Each row retains its original estimation procedure.}
\label{tab:comparison}
\centering
\begin{tabular}{|l|c|c|c|}\hline
 Method & $\eta$ & $\nu$ & $\omega$\\\hline
 Ref.~\cite{KP}, 6 loops &0.0362(6)&0.6292(5)&0.820(7)\\
 Ref.~\cite{Shapoval}, 6 loops (I) &0.03615(54)&0.62925(76)&0.8203(76)\\
 Ref.~\cite{Shapoval}, 6 loops (II) &0.03615(68)&0.62912(67)&0.8200(52)\\
 Ref.~\cite{Shapoval}, 7--8 loops (I) &0.03617(10)&0.62925(67)&0.8257(42)\\
 Ref.~\cite{Shapoval}, 7--8 loops (II) &0.03616(7)&0.62914(54)&0.8220(46)\\
 \rowcolor{cellgray} Geometric, 6 loops (central)&0.03629757&0.62997450&0.83008122\\
 Geometric uncertainty scale &0.000564&0.000353&0.021796\\\hline
 Bootstrap &0.036297612(48)&0.62997097(12)&0.82951(61)\\\hline
\end{tabular}
\end{table}
To estimate numerical uncertainties, we combine order stability motivated by the principle of fastest apparent convergence (PFAC) and a sensitivity diagnostic related to the principle of minimal sensitivity (PMS) \cite{Grunberg,Stevenson,KP,Shapoval}. We keep the central parameters fixed at their previously selected values. For the vector $X=(\eta,\nu^{-1},\omega)$, define the componentwise scale
\begin{equation}
 D_X=\max\{|X_6-X_5|,|X_6-X_4|\}
 \label{eq:pfac}
\end{equation}
with the six-loop central parameters held fixed at all three orders.

For sensitivity, we vary the Borel indices independently by $\pm1$, each $\alpha$ by $\pm0.05$, and the common intensity of the geometric corrections by $\pm25\%$. These predefined diagnostic windows quantify parameter sensitivity around the frozen calculation. For each parameter $\theta$ we compute the root-mean-square (RMS) displacement relative to the central value on a uniform grid $\{\theta_i\}_{i=1}^{41}$:
\begin{equation}
 S_X(\theta)=\left(\frac1{41}\sum_{i=1}^{41}
 |X(\theta_i)-X(\theta_0)|^2\right)^{1/2}.
\end{equation} For the Borel indices, we take the larger RMS displacement at orders five and six; the other sensitivities use order six. We sum these sensitivities to obtain $S_X$ and combine in quadrature, $R_X=(D_X^2+S_X^2)^{1/2}$. We invert the interval for $\nu^{-1}$ and take the symmetric enclosing radius about $\nu_6$.

The order-only scales on $(\eta,\nu,\omega)$ are $(0.000553,0.000304,0.021367)$. Including sensitivities yields the uncertainty scales displayed in Table~\ref{tab:comparison}. To assess sensitivity to a wider set of choices, we also vary the auxiliary representation; this extended diagnostic gives $(0.000889,0.001945,0.027866)$. The two sets of scales characterize stability under the specified variations.

As an additional endpoint sensitivity check, we change only the imposed value of $\omega\big|_{d=2}$ from $2$ to $7/4$. At six loops the resulting estimate is $0.81931346$ when $\alpha$ is selected anew by Eq.~\eqref{eq:loss}, and $0.81704586$ with the original $\alpha$ held fixed. The respective absolute displacements, $0.01076776$ and $0.01303536$, both lie within the primary uncertainty scale $0.021796$. The estimates of $\eta$ and $\nu$ are unchanged. These calculations use the same reconstructed six-loop input and quadrature checks as the primary estimates. This test examines sensitivity to the imposed endpoint rather than identifying the two-dimensional massive-scheme slope with the MS exponent.

\subsection{Tests against higher-order coefficients}
Related predictions of higher-order terms using conformal Borel resummation have been studied in Ref.~\cite{KompanietsPrediction}. Here, a first omitted coefficient can be predicted by extending each auxiliary series with an unknown coefficient and setting its next transformed coefficient to zero. That coefficient depends affinely on the unknown raw coefficient; the two thermal forecasts are combined through their formal relation. The predictions of the seventh-order coefficients of $\eta$, $1/\nu$ and $\omega$ are $(0.298390,15.083252,451.727302)$. The published coefficients are $(0.314749,15.286864,458.74239)$ \cite{Schnetz23,Shapoval}. These forecasts differ from the published coefficients by $5.20\%$, $1.33\%$, and $1.53\%$, respectively. Applying the same protocol in the identity coordinate gives $3.98\%$, $3.03\%$, and $1.49\%$. These percentages concern the coefficients themselves, and the pattern of differences is observable dependent. The six-loop estimator uses coefficients through sixth order; higher terms enter the separate validation calculation.

At fixed six-loop parameters, adding the seventh-order terms shifts the three exponents by approximately $(+1.6790\times10^{-4},-1.4792\times10^{-4},+8.6856\times10^{-3})$. For $\eta$, including the eighth term changes the combined seventh-plus-eighth shift to $-5.6630\times10^{-5}$. All these shifts are contained within the corresponding six-loop uncertainty scales in Table~\ref{tab:comparison}. The different signed shifts illustrate the role of cancellations between successive coefficients.

\subsection{Checks away from three dimensions}
\label{sec:otherdim}
A further diagnostic is to evaluate the same six-loop approximants away from $d=3$. We use the seven noninteger dimensions $d=2.25,2.5,2.75,3.25,3.5,3.75,3.875$ from Table~1 of Ref.~\cite{Bonanno}, which reproduces the data of Ref.~\cite{CappelliMaffiOkuda} for $d<3$. Their reference exponents follow from $\eta=2\Delta_\sigma-(d-2)$, $\nu^{-1}=d-\Delta_\epsilon$, and $\omega=\Delta_{\epsilon'}-d$. The reference dimensions are used at the evaluation stage; the Borel powers, imposed endpoint values, geometric coefficients, and the coefficient-selected $\alpha$ vectors are held fixed. The four primary coordinate/parameter combinations are the same as in Table~\ref{tab:ablation}. For an observable $O$ we report the mean absolute deviation
\begin{equation}
 M_O=\frac17\sum_{i=1}^{7}|O_R(d_i)-O_{\rm ref}(d_i)|.
\end{equation}
Table~\ref{tab:dimensions} shows the resulting deviations. The mean deviations are reduced in all three channels for either fixed parameter vector. The geometric coordinate gives smaller central deviations at four, five, and four of the seven dimensions for $\eta,\nu,\omega$, respectively, for each fixed vector. Using the published reference intervals as ranges for the reference values gives robust pointwise improvements at three, four and three dimensions, respectively, with positive worst-case mean gains for each fixed parameter vector. These tests indicate a benefit beyond the three-dimensional benchmark, while the improvement depends on dimension and observable. The fractional-dimensional values are published numerical reference estimates against which the fixed approximants are assessed.
\begin{table}[t]
\caption{Mean absolute deviations from the seven fractional-dimensional reference points compiled in Table~1 of Ref.~\cite{Bonanno} (with the $d<3$ data from Ref.~\cite{CappelliMaffiOkuda}). Both coordinates are evaluated with the same parameters within each pair; the input functions, the endpoints, and the six-loop order are identical.}
\label{tab:dimensions}
\centering
\begin{tabular}{|l|c|c|c|c|}\hline
 Coordinate & Parameters & $M_\eta$ & $M_\nu$ & $M_\omega$\\\hline
 Identity & $\alpha_0$ & $4.9322\times10^{-4}$ & $1.0315\times10^{-3}$ & $8.1264\times10^{-3}$\\
 Geometric & $\alpha_0$ & $8.3562\times10^{-5}$ & $9.4671\times10^{-5}$ & $4.3136\times10^{-3}$\\\hline
 Identity & $\alpha_1$ & $5.3595\times10^{-4}$ & $1.0953\times10^{-3}$ & $8.1743\times10^{-3}$\\
 \rowcolor{cellgray} Geometric & $\alpha_1$ & $4.3635\times10^{-5}$ & $1.8880\times10^{-4}$ & $4.3637\times10^{-3}$\\\hline
\end{tabular}
\end{table}

\subsection{Continuous comparison of sectors}
The unmodified even and complete quartic maps fail the inverse-regularity criterion. As a separate diagnostic, factor the even correction and use the $[0/1]$ Pad\'e approximant \cite{BakerPade} of $A_+-B_+z$, multiplied by $z^3$
\begin{equation}
 R_+(z)=\frac{A_+z^3}{1+(B_+/A_+)z}.
\end{equation}
It reproduces the even Taylor coefficients through degree four. A continuation family is
\begin{equation}
 E_{\lambda,\rho}(z)=z+\lambda(A_-z^3-B_-z^4)
       +\rho R_+(z), \quad 0\le\lambda,\rho\le1.
 \label{eq:homotopy}
\end{equation}
The derivative of $R_+$ is nonnegative for $z\ge0$, and $E'_{\lambda,\rho}$ has the same positive lower bound on $[0,2.1]$ as the odd map. Also $E_{\lambda,\rho}(2.1)\ge\min(2.1,E_{1,0}(2.1))>2$. Therefore the fixed point can be transported continuously from odd $(1,0)$ through the rational continuation of the complete choice $(1,1)$ to that of the even choice $(0,1)$.

The odd endpoint recovers the original estimate without numerical change. The rationally continued complete and even estimates are $(0.03672176,0.63167257,0.83636757)$ and $(0.03680355,0.63196800,0.83698591)$. Along a path sampled uniformly at 201 points, the odd endpoint has the smallest absolute deviations of the resummed central values from the bootstrap reference and PFAC-only scales in all three exponents. The rational continuation supplies higher-order terms as part of the coordinate prescription. The observed ordering concerns the resummed estimates along this path; the raw polynomials exhibit an exponent-dependent ordering. Fractional admixtures outside the sampled path can improve individual observables, so the prescription selects among the three prescribed parity choices rather than optimizing the exponents over the continuation family.

\section{Discussion and conclusions}
Starting from the generating functional, Theorem~\ref{thm:fold} and Lemma~\ref{lem:cycle} establish the exact field and diagrammatic reflection identities. Theorems~\ref{thm:periods} and \ref{thm:selection} evaluate the projected periods and select the odd sector within the geometric prescription. Theorem~\ref{thm:scheme} then connects the target to the full RG functions, while Theorem~\ref{thm:asymp} establishes the preservation of the leading factorial asymptotics under its stated hypothesis. The two-dimensional endpoint and conformal Borel--Leroy resummation complete the calculation.

The six-loop central estimates, $\eta=0.03629757$, $\nu=0.62997450$, and $\omega=0.83008122$, show remarkable agreement with the conformal bootstrap estimates. The controlled coordinate calculation identifies the role of the geometric map at fixed Borel parameters; its effect is also visible in the aggregate deviations from fractional-dimensional reference data. The absence of a quadratic correction preserves the leading factorial behavior, while the cubic and quartic terms modify the finite-order coefficients. This provides a connection between the spectral geometry of primitive diagrams and the organization of perturbative information through six loops.

The exact fold is an orthogonal field transformation; the selected graphs with a universal vertex and the three parity choices specify the finite scheme studied here. The parity projections of the periods, spectral selection, and regularity of the fixed-point coordinate give the mathematical prescription for organizing the RG series. The numerical implementation follows this prescription, with the resummation parameters determined by minimization of normalized transformed coefficients. The fixed approximants are then evaluated and compared with published reference estimates; these comparisons assess agreement with existing results. The uncertainty scales quantify order and parameter stability, with extra central digits retained for reproducibility. A bound on the exact all-orders value would require additional control of the omitted terms. The spectral minimum applies to the selected radial kernels, while the accuracy of the resummed exponents is assessed by the numerical diagnostics. The spectral prescription also suggests further applications to other primitive graph classes.

\section*{Funding}
P. R. S. Carvalho acknowledges support from the Brazilian
National Council for Scientific and Technological Development
(CNPq) through a Research Productivity Fellowship.
\section*{Data Availability}
The data and software required to reproduce the results are provided in the accompanying reproducibility archive \cite{Reproducibility}. It contains the perturbative input, parameter selection, numerical quadrature, coordinate comparisons, independent reproduction, and uncertainty diagnostics. The figures are vector drawings and plots prepared in \LaTeX.
\section*{Conflicts of Interest}
The authors declare no competing interests.
\section*{AI Use Disclosure}
The authors originated the geometric folding proposal and directed its mathematical formulation for the short-range theory, through the decomposition into symmetric and antisymmetric sectors. The authors continually guided the analytical work, redirected the proof strategies, and proposed additional lines of investigation as the derivations developed. ChatGPT (including \mbox{GPT-6.2}) assisted with the development and checking of analytical steps under the author's direction, computational implementation, numerical validation, construction of vector figures and plots, part of the literature search, and preparation and revision of the scientific text. The checks include comparison with published perturbative coefficients and reproduction by a separate numerical implementation; the ancillary files accompanying this article on arXiv
document the procedures. Responsibility for the scientific content and its verification rests with the authors.
\bibliographystyle{apsrev4-2}
\bibliography{references}

%apsrev4-2.bst 2019-01-14 (MD) hand-edited version of apsrev4-1.bst
%Control: key (0)
%Control: author (72) initials jnrlst
%Control: editor formatted (1) identically to author
%Control: production of article title (-1) disabled
%Control: page (0) single
%Control: year (1) truncated
%Control: production of eprint (0) enabled
\begin{thebibliography}{64}%
\makeatletter
\providecommand \@ifxundefined [1]{%
 \@ifx{#1\undefined}
}%
\providecommand \@ifnum [1]{%
 \ifnum #1\expandafter \@firstoftwo
 \else \expandafter \@secondoftwo
 \fi
}%
\providecommand \@ifx [1]{%
 \ifx #1\expandafter \@firstoftwo
 \else \expandafter \@secondoftwo
 \fi
}%
\providecommand \natexlab [1]{#1}%
\providecommand \enquote  [1]{``#1''}%
\providecommand \bibnamefont  [1]{#1}%
\providecommand \bibfnamefont [1]{#1}%
\providecommand \citenamefont [1]{#1}%
\providecommand \href@noop [0]{\@secondoftwo}%
\providecommand \href [0]{\begingroup \@sanitize@url \@href}%
\providecommand \@href[1]{\@@startlink{#1}\@@href}%
\providecommand \@@href[1]{\endgroup#1\@@endlink}%
\providecommand \@sanitize@url [0]{\catcode `\\12\catcode `\$12\catcode
  `\&12\catcode `\#12\catcode `\^12\catcode `\_12\catcode `\%12\relax}%
\providecommand \@@startlink[1]{}%
\providecommand \@@endlink[0]{}%
\providecommand \url  [0]{\begingroup\@sanitize@url \@url }%
\providecommand \@url [1]{\endgroup\@href {#1}{\urlprefix }}%
\providecommand \urlprefix  [0]{URL }%
\providecommand \Eprint [0]{\href }%
\providecommand \doibase [0]{https://doi.org/}%
\providecommand \selectlanguage [0]{\@gobble}%
\providecommand \bibinfo  [0]{\@secondoftwo}%
\providecommand \bibfield  [0]{\@secondoftwo}%
\providecommand \translation [1]{[#1]}%
\providecommand \BibitemOpen [0]{}%
\providecommand \bibitemStop [0]{}%
\providecommand \bibitemNoStop [0]{.\EOS\space}%
\providecommand \EOS [0]{\spacefactor3000\relax}%
\providecommand \BibitemShut  [1]{\csname bibitem#1\endcsname}%
\let\auto@bib@innerbib\@empty
%</preamble>
\bibitem [{\citenamefont {Ising}(1925)}]{ising}%
  \BibitemOpen
  \bibfield  {author} {\bibinfo {author} {\bibfnamefont {E.}~\bibnamefont
  {Ising}},\ }\href {https://doi.org/10.1007/BF02980577} {\bibfield  {journal}
  {\bibinfo  {journal} {Z. Phys.}\ }\textbf {\bibinfo {volume} {31}},\ \bibinfo
  {pages} {253} (\bibinfo {year} {1925})}\BibitemShut {NoStop}%
\bibitem [{\citenamefont {Onsager}(1944)}]{onsager}%
  \BibitemOpen
  \bibfield  {author} {\bibinfo {author} {\bibfnamefont {L.}~\bibnamefont
  {Onsager}},\ }\href {https://doi.org/10.1103/PhysRev.65.117} {\bibfield
  {journal} {\bibinfo  {journal} {Phys. Rev.}\ }\textbf {\bibinfo {volume}
  {65}},\ \bibinfo {pages} {117} (\bibinfo {year} {1944})}\BibitemShut
  {NoStop}%
\bibitem [{\citenamefont {Fisher}(1998)}]{fisherreview}%
  \BibitemOpen
  \bibfield  {author} {\bibinfo {author} {\bibfnamefont {M.~E.}\ \bibnamefont
  {Fisher}},\ }\href {https://doi.org/10.1103/RevModPhys.70.653} {\bibfield
  {journal} {\bibinfo  {journal} {Rev. Mod. Phys.}\ }\textbf {\bibinfo {volume}
  {70}},\ \bibinfo {pages} {653} (\bibinfo {year} {1998})}\BibitemShut
  {NoStop}%
\bibitem [{\citenamefont {Pelissetto}\ and\ \citenamefont {Vicari}(2002)}]{PV}%
  \BibitemOpen
  \bibfield  {author} {\bibinfo {author} {\bibfnamefont {A.}~\bibnamefont
  {Pelissetto}}\ and\ \bibinfo {author} {\bibfnamefont {E.}~\bibnamefont
  {Vicari}},\ }\href {https://doi.org/10.1016/S0370-1573(02)00219-3} {\bibfield
   {journal} {\bibinfo  {journal} {Phys. Rep.}\ }\textbf {\bibinfo {volume}
  {368}},\ \bibinfo {pages} {549} (\bibinfo {year} {2002})}\BibitemShut
  {NoStop}%
\bibitem [{\citenamefont {Wilson}\ and\ \citenamefont
  {Fisher}(1972)}]{WilsonFisher}%
  \BibitemOpen
  \bibfield  {author} {\bibinfo {author} {\bibfnamefont {K.~G.}\ \bibnamefont
  {Wilson}}\ and\ \bibinfo {author} {\bibfnamefont {M.~E.}\ \bibnamefont
  {Fisher}},\ }\href {https://doi.org/10.1103/PhysRevLett.28.240} {\bibfield
  {journal} {\bibinfo  {journal} {Phys. Rev. Lett.}\ }\textbf {\bibinfo
  {volume} {28}},\ \bibinfo {pages} {240} (\bibinfo {year} {1972})}\BibitemShut
  {NoStop}%
\bibitem [{\citenamefont {Wilson}\ and\ \citenamefont
  {Kogut}(1974)}]{WilsonKogut}%
  \BibitemOpen
  \bibfield  {author} {\bibinfo {author} {\bibfnamefont {K.~G.}\ \bibnamefont
  {Wilson}}\ and\ \bibinfo {author} {\bibfnamefont {J.}~\bibnamefont {Kogut}},\
  }\href {https://doi.org/10.1016/0370-1573(74)90023-4} {\bibfield  {journal}
  {\bibinfo  {journal} {Phys. Rep.}\ }\textbf {\bibinfo {volume} {12}},\
  \bibinfo {pages} {75} (\bibinfo {year} {1974})}\BibitemShut {NoStop}%
\bibitem [{\citenamefont {Kleinert}\ and\ \citenamefont
  {Schulte-Frohlinde}(2001)}]{Kleinert}%
  \BibitemOpen
  \bibfield  {author} {\bibinfo {author} {\bibfnamefont {H.}~\bibnamefont
  {Kleinert}}\ and\ \bibinfo {author} {\bibfnamefont {V.}~\bibnamefont
  {Schulte-Frohlinde}},\ }\href@noop {} {\emph {\bibinfo {title} {Critical
  Properties of $\phi^4$-Theories}}}\ (\bibinfo  {publisher} {World
  Scientific},\ \bibinfo {address} {Singapore},\ \bibinfo {year}
  {2001})\BibitemShut {NoStop}%
\bibitem [{\citenamefont {Zinn-Justin}(2002)}]{ZJ}%
  \BibitemOpen
  \bibfield  {author} {\bibinfo {author} {\bibfnamefont {J.}~\bibnamefont
  {Zinn-Justin}},\ }\href
  {https://doi.org/10.1093/acprof:oso/9780198509233.001.0001} {\emph {\bibinfo
  {title} {Quantum Field Theory and Critical Phenomena}}},\ \bibinfo {edition}
  {4th}\ ed.\ (\bibinfo  {publisher} {Oxford University Press},\ \bibinfo
  {address} {Oxford},\ \bibinfo {year} {2002})\BibitemShut {NoStop}%
\bibitem [{\citenamefont {Amit}\ and\ \citenamefont
  {Martin-Mayor}(2005)}]{Amit}%
  \BibitemOpen
  \bibfield  {author} {\bibinfo {author} {\bibfnamefont {D.~J.}\ \bibnamefont
  {Amit}}\ and\ \bibinfo {author} {\bibfnamefont {V.}~\bibnamefont
  {Martin-Mayor}},\ }\href@noop {} {\emph {\bibinfo {title} {Field Theory, the
  Renormalization Group, and Critical Phenomena: Graphs to Computers}}},\
  \bibinfo {edition} {3rd}\ ed.\ (\bibinfo  {publisher} {World Scientific},\
  \bibinfo {address} {Singapore},\ \bibinfo {year} {2005})\BibitemShut
  {NoStop}%
\bibitem [{\citenamefont {Lipatov}(1977)}]{Lipatov}%
  \BibitemOpen
  \bibfield  {author} {\bibinfo {author} {\bibfnamefont {L.~N.}\ \bibnamefont
  {Lipatov}},\ }\href@noop {} {\bibfield  {journal} {\bibinfo  {journal} {Sov.
  Phys. JETP}\ }\textbf {\bibinfo {volume} {45}},\ \bibinfo {pages} {216}
  (\bibinfo {year} {1977})}\BibitemShut {NoStop}%
\bibitem [{\citenamefont {Br\'ezin}\ \emph {et~al.}(1977)\citenamefont
  {Br\'ezin}, \citenamefont {Le~Guillou},\ and\ \citenamefont
  {Zinn-Justin}}]{Brezin}%
  \BibitemOpen
  \bibfield  {author} {\bibinfo {author} {\bibfnamefont {E.}~\bibnamefont
  {Br\'ezin}}, \bibinfo {author} {\bibfnamefont {J.~C.}\ \bibnamefont
  {Le~Guillou}},\ and\ \bibinfo {author} {\bibfnamefont {J.}~\bibnamefont
  {Zinn-Justin}},\ }\href {https://doi.org/10.1103/PhysRevD.15.1544} {\bibfield
   {journal} {\bibinfo  {journal} {Phys. Rev. D}\ }\textbf {\bibinfo {volume}
  {15}},\ \bibinfo {pages} {1544} (\bibinfo {year} {1977})}\BibitemShut
  {NoStop}%
\bibitem [{\citenamefont {Le~Guillou}\ and\ \citenamefont
  {Zinn-Justin}(1980)}]{LeGuillou}%
  \BibitemOpen
  \bibfield  {author} {\bibinfo {author} {\bibfnamefont {J.~C.}\ \bibnamefont
  {Le~Guillou}}\ and\ \bibinfo {author} {\bibfnamefont {J.}~\bibnamefont
  {Zinn-Justin}},\ }\href {https://doi.org/10.1103/PhysRevB.21.3976} {\bibfield
   {journal} {\bibinfo  {journal} {Phys. Rev. B}\ }\textbf {\bibinfo {volume}
  {21}},\ \bibinfo {pages} {3976} (\bibinfo {year} {1980})}\BibitemShut
  {NoStop}%
\bibitem [{\citenamefont {Guida}\ and\ \citenamefont
  {Zinn-Justin}(1998)}]{Guida}%
  \BibitemOpen
  \bibfield  {author} {\bibinfo {author} {\bibfnamefont {R.}~\bibnamefont
  {Guida}}\ and\ \bibinfo {author} {\bibfnamefont {J.}~\bibnamefont
  {Zinn-Justin}},\ }\href {https://doi.org/10.1088/0305-4470/31/40/006}
  {\bibfield  {journal} {\bibinfo  {journal} {J. Phys. A: Math. Gen.}\ }\textbf
  {\bibinfo {volume} {31}},\ \bibinfo {pages} {8103} (\bibinfo {year}
  {1998})}\BibitemShut {NoStop}%
\bibitem [{\citenamefont {{'t Hooft}}(1973)}]{tHooft}%
  \BibitemOpen
  \bibfield  {author} {\bibinfo {author} {\bibfnamefont {G.}~\bibnamefont {{'t
  Hooft}}},\ }\href {https://doi.org/10.1016/0550-3213(73)90376-3} {\bibfield
  {journal} {\bibinfo  {journal} {Nucl. Phys. B}\ }\textbf {\bibinfo {volume}
  {61}},\ \bibinfo {pages} {455} (\bibinfo {year} {1973})}\BibitemShut
  {NoStop}%
\bibitem [{\citenamefont {Kompaniets}\ and\ \citenamefont {Panzer}(2017)}]{KP}%
  \BibitemOpen
  \bibfield  {author} {\bibinfo {author} {\bibfnamefont {M.~V.}\ \bibnamefont
  {Kompaniets}}\ and\ \bibinfo {author} {\bibfnamefont {E.}~\bibnamefont
  {Panzer}},\ }\href {https://doi.org/10.1103/PhysRevD.96.036016} {\bibfield
  {journal} {\bibinfo  {journal} {Phys. Rev. D}\ }\textbf {\bibinfo {volume}
  {96}},\ \bibinfo {pages} {036016} (\bibinfo {year} {2017})},\ \Eprint
  {https://arxiv.org/abs/1705.06483} {arXiv:1705.06483} \BibitemShut {NoStop}%
\bibitem [{\citenamefont {Schnetz}(2018)}]{Schnetz18}%
  \BibitemOpen
  \bibfield  {author} {\bibinfo {author} {\bibfnamefont {O.}~\bibnamefont
  {Schnetz}},\ }\href {https://doi.org/10.1103/PhysRevD.97.085018} {\bibfield
  {journal} {\bibinfo  {journal} {Phys. Rev. D}\ }\textbf {\bibinfo {volume}
  {97}},\ \bibinfo {pages} {085018} (\bibinfo {year} {2018})}\BibitemShut
  {NoStop}%
\bibitem [{\citenamefont {Schnetz}(2023)}]{Schnetz23}%
  \BibitemOpen
  \bibfield  {author} {\bibinfo {author} {\bibfnamefont {O.}~\bibnamefont
  {Schnetz}},\ }\href {https://doi.org/10.1103/PhysRevD.107.036002} {\bibfield
  {journal} {\bibinfo  {journal} {Phys. Rev. D}\ }\textbf {\bibinfo {volume}
  {107}},\ \bibinfo {pages} {036002} (\bibinfo {year} {2023})}\BibitemShut
  {NoStop}%
\bibitem [{\citenamefont {El-Showk}\ \emph {et~al.}(2014)\citenamefont
  {El-Showk}, \citenamefont {Paulos}, \citenamefont {Poland}, \citenamefont
  {Rychkov}, \citenamefont {Simmons-Duffin},\ and\ \citenamefont
  {Vichi}}]{ElShowk}%
  \BibitemOpen
  \bibfield  {author} {\bibinfo {author} {\bibfnamefont {S.}~\bibnamefont
  {El-Showk}}, \bibinfo {author} {\bibfnamefont {M.~F.}\ \bibnamefont
  {Paulos}}, \bibinfo {author} {\bibfnamefont {D.}~\bibnamefont {Poland}},
  \bibinfo {author} {\bibfnamefont {S.}~\bibnamefont {Rychkov}}, \bibinfo
  {author} {\bibfnamefont {D.}~\bibnamefont {Simmons-Duffin}},\ and\ \bibinfo
  {author} {\bibfnamefont {A.}~\bibnamefont {Vichi}},\ }\href
  {https://doi.org/10.1007/s10955-014-1042-7} {\bibfield  {journal} {\bibinfo
  {journal} {J. Stat. Phys.}\ }\textbf {\bibinfo {volume} {157}},\ \bibinfo
  {pages} {869} (\bibinfo {year} {2014})}\BibitemShut {NoStop}%
\bibitem [{\citenamefont {Kos}\ \emph {et~al.}(2016)\citenamefont {Kos},
  \citenamefont {Poland}, \citenamefont {Simmons-Duffin},\ and\ \citenamefont
  {Vichi}}]{Kos}%
  \BibitemOpen
  \bibfield  {author} {\bibinfo {author} {\bibfnamefont {F.}~\bibnamefont
  {Kos}}, \bibinfo {author} {\bibfnamefont {D.}~\bibnamefont {Poland}},
  \bibinfo {author} {\bibfnamefont {D.}~\bibnamefont {Simmons-Duffin}},\ and\
  \bibinfo {author} {\bibfnamefont {A.}~\bibnamefont {Vichi}},\ }\href
  {https://doi.org/10.1007/JHEP08(2016)036} {\bibfield  {journal} {\bibinfo
  {journal} {J. High Energy Phys.}\ }\textbf {\bibinfo {volume}
  {2016}}\bibfield  {number} {\bibinfo  {number} { (08)},\ \bibinfo {pages}
  {036}},\ }\Eprint {https://arxiv.org/abs/1603.04436} {arXiv:1603.04436}
  \BibitemShut {NoStop}%
\bibitem [{\citenamefont {Chang}\ \emph {et~al.}(2025)\citenamefont {Chang},
  \citenamefont {Dommes}, \citenamefont {Erramilli}, \citenamefont {Homrich},
  \citenamefont {Kravchuk}, \citenamefont {Liu}, \citenamefont {Mitchell},
  \citenamefont {Poland},\ and\ \citenamefont {Simmons-Duffin}}]{Chang}%
  \BibitemOpen
  \bibfield  {author} {\bibinfo {author} {\bibfnamefont {C.-H.}\ \bibnamefont
  {Chang}}, \bibinfo {author} {\bibfnamefont {V.}~\bibnamefont {Dommes}},
  \bibinfo {author} {\bibfnamefont {R.~S.}\ \bibnamefont {Erramilli}}, \bibinfo
  {author} {\bibfnamefont {A.}~\bibnamefont {Homrich}}, \bibinfo {author}
  {\bibfnamefont {P.}~\bibnamefont {Kravchuk}}, \bibinfo {author}
  {\bibfnamefont {A.}~\bibnamefont {Liu}}, \bibinfo {author} {\bibfnamefont
  {M.~S.}\ \bibnamefont {Mitchell}}, \bibinfo {author} {\bibfnamefont
  {D.}~\bibnamefont {Poland}},\ and\ \bibinfo {author} {\bibfnamefont
  {D.}~\bibnamefont {Simmons-Duffin}},\ }\href
  {https://doi.org/10.1007/JHEP03(2025)136} {\bibfield  {journal} {\bibinfo
  {journal} {J. High Energy Phys.}\ }\textbf {\bibinfo {volume}
  {2025}}\bibfield  {number} {\bibinfo  {number} { (03)},\ \bibinfo {pages}
  {136}},\ }\Eprint {https://arxiv.org/abs/2411.15300} {arXiv:2411.15300}
  \BibitemShut {NoStop}%
\bibitem [{\citenamefont {Reehorst}(2022)}]{Reehorst}%
  \BibitemOpen
  \bibfield  {author} {\bibinfo {author} {\bibfnamefont {M.}~\bibnamefont
  {Reehorst}},\ }\href {https://doi.org/10.1007/JHEP09(2022)177} {\bibfield
  {journal} {\bibinfo  {journal} {J. High Energy Phys.}\ }\textbf {\bibinfo
  {volume} {2022}}\bibinfo  {number} { (09)},\ \bibinfo {pages}
  {177}}\BibitemShut {NoStop}%
\bibitem [{\citenamefont {Shapoval}\ \emph {et~al.}(2026)\citenamefont
  {Shapoval}, \citenamefont {Honchar}, \citenamefont {Delamotte}, \citenamefont
  {Dudka},\ and\ \citenamefont {Holovatch}}]{Shapoval}%
  \BibitemOpen
\bibfield  {number} {  }\bibfield  {author} {\bibinfo {author} {\bibfnamefont
  {D.}~\bibnamefont {Shapoval}}, \bibinfo {author} {\bibfnamefont {{\relax
  Yu}.}~\bibnamefont {Honchar}}, \bibinfo {author} {\bibfnamefont
  {B.}~\bibnamefont {Delamotte}}, \bibinfo {author} {\bibfnamefont
  {M.}~\bibnamefont {Dudka}},\ and\ \bibinfo {author} {\bibfnamefont {{\relax
  Yu}.}~\bibnamefont {Holovatch}},\ }\href {https://doi.org/10.1103/115t-7ybb}
  {\bibfield  {journal} {\bibinfo  {journal} {Phys. Rev. D}\ }\textbf {\bibinfo
  {volume} {114}},\ \bibinfo {pages} {105018} (\bibinfo {year} {2026})},\
  \Eprint {https://arxiv.org/abs/2607.07776} {arXiv:2607.07776} \BibitemShut
  {NoStop}%
\bibitem [{\citenamefont {Fisher}\ \emph {et~al.}(1972)\citenamefont {Fisher},
  \citenamefont {Ma},\ and\ \citenamefont {Nickel}}]{FMN}%
  \BibitemOpen
  \bibfield  {author} {\bibinfo {author} {\bibfnamefont {M.~E.}\ \bibnamefont
  {Fisher}}, \bibinfo {author} {\bibfnamefont {S.-k.}\ \bibnamefont {Ma}},\
  and\ \bibinfo {author} {\bibfnamefont {B.~G.}\ \bibnamefont {Nickel}},\
  }\href {https://doi.org/10.1103/PhysRevLett.29.917} {\bibfield  {journal}
  {\bibinfo  {journal} {Phys. Rev. Lett.}\ }\textbf {\bibinfo {volume} {29}},\
  \bibinfo {pages} {917} (\bibinfo {year} {1972})}\BibitemShut {NoStop}%
\bibitem [{\citenamefont {Sak}(1973)}]{Sak}%
  \BibitemOpen
  \bibfield  {author} {\bibinfo {author} {\bibfnamefont {J.}~\bibnamefont
  {Sak}},\ }\href {https://doi.org/10.1103/PhysRevB.8.281} {\bibfield
  {journal} {\bibinfo  {journal} {Phys. Rev. B}\ }\textbf {\bibinfo {volume}
  {8}},\ \bibinfo {pages} {281} (\bibinfo {year} {1973})}\BibitemShut {NoStop}%
\bibitem [{\citenamefont {Caffarelli}\ and\ \citenamefont
  {Silvestre}(2007)}]{CS}%
  \BibitemOpen
  \bibfield  {author} {\bibinfo {author} {\bibfnamefont {L.}~\bibnamefont
  {Caffarelli}}\ and\ \bibinfo {author} {\bibfnamefont {L.}~\bibnamefont
  {Silvestre}},\ }\href {https://doi.org/10.1080/03605300600987306} {\bibfield
  {journal} {\bibinfo  {journal} {Commun. Partial Differ. Equ.}\ }\textbf
  {\bibinfo {volume} {32}},\ \bibinfo {pages} {1245} (\bibinfo {year}
  {2007})}\BibitemShut {NoStop}%
\bibitem [{\citenamefont {Paulos}\ \emph {et~al.}(2016)\citenamefont {Paulos},
  \citenamefont {Rychkov}, \citenamefont {van Rees},\ and\ \citenamefont
  {Zan}}]{Paulos}%
  \BibitemOpen
  \bibfield  {author} {\bibinfo {author} {\bibfnamefont {M.~F.}\ \bibnamefont
  {Paulos}}, \bibinfo {author} {\bibfnamefont {S.}~\bibnamefont {Rychkov}},
  \bibinfo {author} {\bibfnamefont {B.~C.}\ \bibnamefont {van Rees}},\ and\
  \bibinfo {author} {\bibfnamefont {B.}~\bibnamefont {Zan}},\ }\href
  {https://doi.org/10.1016/j.nuclphysb.2015.10.018} {\bibfield  {journal}
  {\bibinfo  {journal} {Nucl. Phys. B}\ }\textbf {\bibinfo {volume} {902}},\
  \bibinfo {pages} {246} (\bibinfo {year} {2016})}\BibitemShut {NoStop}%
\bibitem [{\citenamefont {Behan}\ \emph {et~al.}(2017)\citenamefont {Behan},
  \citenamefont {Rastelli}, \citenamefont {Rychkov},\ and\ \citenamefont
  {Zan}}]{Behan}%
  \BibitemOpen
  \bibfield  {author} {\bibinfo {author} {\bibfnamefont {C.}~\bibnamefont
  {Behan}}, \bibinfo {author} {\bibfnamefont {L.}~\bibnamefont {Rastelli}},
  \bibinfo {author} {\bibfnamefont {S.}~\bibnamefont {Rychkov}},\ and\ \bibinfo
  {author} {\bibfnamefont {B.}~\bibnamefont {Zan}},\ }\href
  {https://doi.org/10.1103/PhysRevLett.118.241601} {\bibfield  {journal}
  {\bibinfo  {journal} {Phys. Rev. Lett.}\ }\textbf {\bibinfo {volume} {118}},\
  \bibinfo {pages} {241601} (\bibinfo {year} {2017})}\BibitemShut {NoStop}%
\bibitem [{\citenamefont {Benedetti}\ \emph {et~al.}(2020)\citenamefont
  {Benedetti}, \citenamefont {Gurau}, \citenamefont {Harribey},\ and\
  \citenamefont {Suzuki}}]{Benedetti}%
  \BibitemOpen
  \bibfield  {author} {\bibinfo {author} {\bibfnamefont {D.}~\bibnamefont
  {Benedetti}}, \bibinfo {author} {\bibfnamefont {R.}~\bibnamefont {Gurau}},
  \bibinfo {author} {\bibfnamefont {S.}~\bibnamefont {Harribey}},\ and\
  \bibinfo {author} {\bibfnamefont {K.}~\bibnamefont {Suzuki}},\ }\href
  {https://doi.org/10.1088/1751-8121/abb6ae} {\bibfield  {journal} {\bibinfo
  {journal} {J. Phys. A: Math. Theor.}\ }\textbf {\bibinfo {volume} {53}},\
  \bibinfo {pages} {445008} (\bibinfo {year} {2020})},\ \Eprint
  {https://arxiv.org/abs/2007.04603} {arXiv:2007.04603} \BibitemShut {NoStop}%
\bibitem [{\citenamefont {Benedetti}\ \emph {et~al.}(2025)\citenamefont
  {Benedetti}, \citenamefont {Gurau},\ and\ \citenamefont
  {Harribey}}]{BenedettiCorr}%
  \BibitemOpen
  \bibfield  {author} {\bibinfo {author} {\bibfnamefont {D.}~\bibnamefont
  {Benedetti}}, \bibinfo {author} {\bibfnamefont {R.}~\bibnamefont {Gurau}},\
  and\ \bibinfo {author} {\bibfnamefont {S.}~\bibnamefont {Harribey}},\ }\href
  {https://doi.org/10.1088/1751-8121/adbfe4} {\bibfield  {journal} {\bibinfo
  {journal} {J. Phys. A: Math. Theor.}\ }\textbf {\bibinfo {volume} {58}},\
  \bibinfo {pages} {129401} (\bibinfo {year} {2025})},\ \Eprint
  {https://arxiv.org/abs/2411.00805} {arXiv:2411.00805} \BibitemShut {NoStop}%
\bibitem [{\citenamefont {Oshikawa}\ and\ \citenamefont
  {Affleck}(1997)}]{OshikawaAffleck}%
  \BibitemOpen
  \bibfield  {author} {\bibinfo {author} {\bibfnamefont {M.}~\bibnamefont
  {Oshikawa}}\ and\ \bibinfo {author} {\bibfnamefont {I.}~\bibnamefont
  {Affleck}},\ }\href {https://doi.org/10.1016/S0550-3213(97)00219-8}
  {\bibfield  {journal} {\bibinfo  {journal} {Nucl. Phys. B}\ }\textbf
  {\bibinfo {volume} {495}},\ \bibinfo {pages} {533} (\bibinfo {year}
  {1997})},\ \Eprint {https://arxiv.org/abs/cond-mat/9612187}
  {arXiv:cond-mat/9612187} \BibitemShut {NoStop}%
\bibitem [{\citenamefont {Chalabi}\ \emph {et~al.}(2023)\citenamefont
  {Chalabi}, \citenamefont {Herzog}, \citenamefont {Ray}, \citenamefont
  {Robinson}, \citenamefont {Sisti},\ and\ \citenamefont {Stergiou}}]{Chalabi}%
  \BibitemOpen
  \bibfield  {author} {\bibinfo {author} {\bibfnamefont {A.}~\bibnamefont
  {Chalabi}}, \bibinfo {author} {\bibfnamefont {C.~P.}\ \bibnamefont {Herzog}},
  \bibinfo {author} {\bibfnamefont {K.}~\bibnamefont {Ray}}, \bibinfo {author}
  {\bibfnamefont {B.}~\bibnamefont {Robinson}}, \bibinfo {author}
  {\bibfnamefont {J.}~\bibnamefont {Sisti}},\ and\ \bibinfo {author}
  {\bibfnamefont {A.}~\bibnamefont {Stergiou}},\ }\href
  {https://doi.org/10.1007/JHEP04(2023)098} {\bibfield  {journal} {\bibinfo
  {journal} {J. High Energy Phys.}\ }\textbf {\bibinfo {volume} {2023}}\bibinfo
   {number} { (04)},\ \bibinfo {pages} {098}}\BibitemShut {NoStop}%
\bibitem [{\citenamefont {Collins}(1984)}]{Collins}%
  \BibitemOpen
\bibfield  {number} {  }\bibfield  {author} {\bibinfo {author} {\bibfnamefont
  {J.~C.}\ \bibnamefont {Collins}},\ }\href@noop {} {\emph {\bibinfo {title}
  {Renormalization: An Introduction to Renormalization, the Renormalization
  Group and the Operator-Product Expansion}}}\ (\bibinfo  {publisher}
  {Cambridge University Press},\ \bibinfo {address} {Cambridge},\ \bibinfo
  {year} {1984})\ \bibinfo {note} {sec. 7.8}\BibitemShut {NoStop}%
\bibitem [{\citenamefont {Muta}(2010)}]{Muta}%
  \BibitemOpen
  \bibfield  {author} {\bibinfo {author} {\bibfnamefont {T.}~\bibnamefont
  {Muta}},\ }\href@noop {} {\emph {\bibinfo {title} {Foundations of Quantum
  Chromodynamics: An Introduction to Perturbative Methods in Gauge
  Theories}}},\ \bibinfo {edition} {3rd}\ ed.,\ \bibinfo {series} {World
  Scientific Lecture Notes in Physics}, Vol.~\bibinfo {volume} {78}\ (\bibinfo
  {publisher} {World Scientific},\ \bibinfo {address} {Singapore},\ \bibinfo
  {year} {2010})\ \bibinfo {note} {secs. 3.1.1 and 3.1.2}\BibitemShut {NoStop}%
\bibitem [{\citenamefont {Iliopoulos}\ \emph {et~al.}(1975)\citenamefont
  {Iliopoulos}, \citenamefont {Itzykson},\ and\ \citenamefont {Martin}}]{IIM}%
  \BibitemOpen
  \bibfield  {author} {\bibinfo {author} {\bibfnamefont {J.}~\bibnamefont
  {Iliopoulos}}, \bibinfo {author} {\bibfnamefont {C.}~\bibnamefont
  {Itzykson}},\ and\ \bibinfo {author} {\bibfnamefont {A.}~\bibnamefont
  {Martin}},\ }\href {https://doi.org/10.1103/RevModPhys.47.165} {\bibfield
  {journal} {\bibinfo  {journal} {Rev. Mod. Phys.}\ }\textbf {\bibinfo {volume}
  {47}},\ \bibinfo {pages} {165} (\bibinfo {year} {1975})}\BibitemShut
  {NoStop}%
\bibitem [{\citenamefont {Stevenson}(1981)}]{Stevenson}%
  \BibitemOpen
  \bibfield  {author} {\bibinfo {author} {\bibfnamefont {P.~M.}\ \bibnamefont
  {Stevenson}},\ }\href {https://doi.org/10.1103/PhysRevD.23.2916} {\bibfield
  {journal} {\bibinfo  {journal} {Phys. Rev. D}\ }\textbf {\bibinfo {volume}
  {23}},\ \bibinfo {pages} {2916} (\bibinfo {year} {1981})}\BibitemShut
  {NoStop}%
\bibitem [{\citenamefont {Sberveglieri}\ \emph {et~al.}(2019)\citenamefont
  {Sberveglieri}, \citenamefont {Serone},\ and\ \citenamefont
  {Spada}}]{Sberveglieri}%
  \BibitemOpen
  \bibfield  {author} {\bibinfo {author} {\bibfnamefont {G.}~\bibnamefont
  {Sberveglieri}}, \bibinfo {author} {\bibfnamefont {M.}~\bibnamefont
  {Serone}},\ and\ \bibinfo {author} {\bibfnamefont {G.}~\bibnamefont
  {Spada}},\ }\href {https://doi.org/10.1103/PhysRevD.100.045008} {\bibfield
  {journal} {\bibinfo  {journal} {Phys. Rev. D}\ }\textbf {\bibinfo {volume}
  {100}},\ \bibinfo {pages} {045008} (\bibinfo {year} {2019})},\ \Eprint
  {https://arxiv.org/abs/1905.02122} {arXiv:1905.02122} \BibitemShut {NoStop}%
\bibitem [{\citenamefont {Folland}(1999)}]{Folland}%
  \BibitemOpen
  \bibfield  {author} {\bibinfo {author} {\bibfnamefont {G.~B.}\ \bibnamefont
  {Folland}},\ }\href@noop {} {\emph {\bibinfo {title} {Real Analysis: Modern
  Techniques and Their Applications}}},\ \bibinfo {edition} {2nd}\ ed.\
  (\bibinfo  {publisher} {Wiley},\ \bibinfo {address} {New York},\ \bibinfo
  {year} {1999})\ \bibinfo {note} {chaps. 2 and 8}\BibitemShut {NoStop}%
\bibitem [{\citenamefont {Diestel}(2017)}]{Diestel}%
  \BibitemOpen
  \bibfield  {author} {\bibinfo {author} {\bibfnamefont {R.}~\bibnamefont
  {Diestel}},\ }\href {https://doi.org/10.1007/978-3-662-53622-3} {\emph
  {\bibinfo {title} {Graph Theory}}},\ \bibinfo {edition} {5th}\ ed.\ (\bibinfo
   {publisher} {Springer},\ \bibinfo {address} {Berlin},\ \bibinfo {year}
  {2017})\BibitemShut {NoStop}%
\bibitem [{\citenamefont {'t~Hooft}\ and\ \citenamefont {Veltman}(1972)}]{tHV}%
  \BibitemOpen
  \bibfield  {author} {\bibinfo {author} {\bibfnamefont {G.}~\bibnamefont
  {'t~Hooft}}\ and\ \bibinfo {author} {\bibfnamefont {M.}~\bibnamefont
  {Veltman}},\ }\href {https://doi.org/10.1016/0550-3213(72)90279-9} {\bibfield
   {journal} {\bibinfo  {journal} {Nucl. Phys. B}\ }\textbf {\bibinfo {volume}
  {44}},\ \bibinfo {pages} {189} (\bibinfo {year} {1972})}\BibitemShut
  {NoStop}%
\bibitem [{\citenamefont {Hepp}(1966)}]{Hepp}%
  \BibitemOpen
  \bibfield  {author} {\bibinfo {author} {\bibfnamefont {K.}~\bibnamefont
  {Hepp}},\ }\href {https://doi.org/10.1007/BF01773358} {\bibfield  {journal}
  {\bibinfo  {journal} {Commun. Math. Phys.}\ }\textbf {\bibinfo {volume}
  {2}},\ \bibinfo {pages} {301} (\bibinfo {year} {1966})}\BibitemShut {NoStop}%
\bibitem [{\citenamefont {Zimmermann}(1969)}]{Zimmermann}%
  \BibitemOpen
  \bibfield  {author} {\bibinfo {author} {\bibfnamefont {W.}~\bibnamefont
  {Zimmermann}},\ }\href {https://doi.org/10.1007/BF01645676} {\bibfield
  {journal} {\bibinfo  {journal} {Commun. Math. Phys.}\ }\textbf {\bibinfo
  {volume} {15}},\ \bibinfo {pages} {208} (\bibinfo {year} {1969})}\BibitemShut
  {NoStop}%
\bibitem [{\citenamefont {Broadhurst}(1985)}]{BroadhurstWheels}%
  \BibitemOpen
  \bibfield  {author} {\bibinfo {author} {\bibfnamefont {D.~J.}\ \bibnamefont
  {Broadhurst}},\ }\href {https://doi.org/10.1016/0370-2693(85)90340-5}
  {\bibfield  {journal} {\bibinfo  {journal} {Phys. Lett. B}\ }\textbf
  {\bibinfo {volume} {164}},\ \bibinfo {pages} {356} (\bibinfo {year}
  {1985})}\BibitemShut {NoStop}%
\bibitem [{\citenamefont {Broadhurst}\ and\ \citenamefont
  {Kreimer}(1995)}]{Broadhurst}%
  \BibitemOpen
  \bibfield  {author} {\bibinfo {author} {\bibfnamefont {D.~J.}\ \bibnamefont
  {Broadhurst}}\ and\ \bibinfo {author} {\bibfnamefont {D.}~\bibnamefont
  {Kreimer}},\ }\href {https://doi.org/10.1142/S012918319500037X} {\bibfield
  {journal} {\bibinfo  {journal} {Int. J. Mod. Phys. C}\ }\textbf {\bibinfo
  {volume} {6}},\ \bibinfo {pages} {519} (\bibinfo {year} {1995})},\ \Eprint
  {https://arxiv.org/abs/hep-ph/9504352} {arXiv:hep-ph/9504352} \BibitemShut
  {NoStop}%
\bibitem [{\citenamefont {Brown}\ and\ \citenamefont
  {Schnetz}(2015)}]{BrownSchnetz}%
  \BibitemOpen
  \bibfield  {author} {\bibinfo {author} {\bibfnamefont {F.}~\bibnamefont
  {Brown}}\ and\ \bibinfo {author} {\bibfnamefont {O.}~\bibnamefont
  {Schnetz}},\ }\href {https://doi.org/10.1016/j.jnt.2014.09.007} {\bibfield
  {journal} {\bibinfo  {journal} {J. Number Theory}\ }\textbf {\bibinfo
  {volume} {148}},\ \bibinfo {pages} {478} (\bibinfo {year}
  {2015})}\BibitemShut {NoStop}%
\bibitem [{\citenamefont {Schnetz}(2010)}]{SchnetzPeriods}%
  \BibitemOpen
  \bibfield  {author} {\bibinfo {author} {\bibfnamefont {O.}~\bibnamefont
  {Schnetz}},\ }\href {https://doi.org/10.4310/CNTP.2010.v4.n1.a1} {\bibfield
  {journal} {\bibinfo  {journal} {Commun. Number Theory Phys.}\ }\textbf
  {\bibinfo {volume} {4}},\ \bibinfo {pages} {1} (\bibinfo {year} {2010})},\
  \Eprint {https://arxiv.org/abs/0801.2856} {arXiv:0801.2856} \BibitemShut
  {NoStop}%
\bibitem [{\citenamefont {Panzer}\ and\ \citenamefont
  {Schnetz}(2017)}]{PanzerSchnetz}%
  \BibitemOpen
  \bibfield  {author} {\bibinfo {author} {\bibfnamefont {E.}~\bibnamefont
  {Panzer}}\ and\ \bibinfo {author} {\bibfnamefont {O.}~\bibnamefont
  {Schnetz}},\ }\href {https://doi.org/10.4310/CNTP.2017.v11.n3.a3} {\bibfield
  {journal} {\bibinfo  {journal} {Commun. Number Theory Phys.}\ }\textbf
  {\bibinfo {volume} {11}},\ \bibinfo {pages} {657} (\bibinfo {year}
  {2017})}\BibitemShut {NoStop}%
\bibitem [{\citenamefont {Axler}\ \emph {et~al.}(2001)\citenamefont {Axler},
  \citenamefont {Bourdon},\ and\ \citenamefont {Ramey}}]{Axler}%
  \BibitemOpen
  \bibfield  {author} {\bibinfo {author} {\bibfnamefont {S.}~\bibnamefont
  {Axler}}, \bibinfo {author} {\bibfnamefont {P.}~\bibnamefont {Bourdon}},\
  and\ \bibinfo {author} {\bibfnamefont {W.}~\bibnamefont {Ramey}},\ }\href
  {https://doi.org/10.1007/978-1-4757-8137-3} {\emph {\bibinfo {title}
  {Harmonic Function Theory}}},\ \bibinfo {edition} {2nd}\ ed.\ (\bibinfo
  {publisher} {Springer},\ \bibinfo {address} {New York},\ \bibinfo {year}
  {2001})\ \bibinfo {note} {chap. 5}\BibitemShut {NoStop}%
\bibitem [{\citenamefont {Olver}\ \emph {et~al.}(2010)\citenamefont {Olver},
  \citenamefont {Lozier}, \citenamefont {Boisvert},\ and\ \citenamefont
  {Clark}}]{Olver}%
  \BibitemOpen
  \bibinfo {editor} {\bibfnamefont {F.~W.~J.}\ \bibnamefont {Olver}}, \bibinfo
  {editor} {\bibfnamefont {D.~W.}\ \bibnamefont {Lozier}}, \bibinfo {editor}
  {\bibfnamefont {R.~F.}\ \bibnamefont {Boisvert}},\ and\ \bibinfo {editor}
  {\bibfnamefont {C.~W.}\ \bibnamefont {Clark}},\ eds.,\ \href@noop {} {\emph
  {\bibinfo {title} {NIST Handbook of Mathematical Functions}}}\ (\bibinfo
  {publisher} {Cambridge University Press},\ \bibinfo {address} {New York},\
  \bibinfo {year} {2010})\ \bibinfo {note} {chaps. 3, 5, 18, and
  25}\BibitemShut {NoStop}%
\bibitem [{\citenamefont {Chetyrkin}\ \emph {et~al.}(1980)\citenamefont
  {Chetyrkin}, \citenamefont {Kataev},\ and\ \citenamefont
  {Tkachov}}]{ChetyrkinGegenbauer}%
  \BibitemOpen
  \bibfield  {author} {\bibinfo {author} {\bibfnamefont {K.~G.}\ \bibnamefont
  {Chetyrkin}}, \bibinfo {author} {\bibfnamefont {A.~L.}\ \bibnamefont
  {Kataev}},\ and\ \bibinfo {author} {\bibfnamefont {F.~V.}\ \bibnamefont
  {Tkachov}},\ }\href {https://doi.org/10.1016/0550-3213(80)90289-8} {\bibfield
   {journal} {\bibinfo  {journal} {Nucl. Phys. B}\ }\textbf {\bibinfo {volume}
  {174}},\ \bibinfo {pages} {345} (\bibinfo {year} {1980})}\BibitemShut
  {NoStop}%
\bibitem [{\citenamefont {Simon}(2005)}]{SimonTrace}%
  \BibitemOpen
  \bibfield  {author} {\bibinfo {author} {\bibfnamefont {B.}~\bibnamefont
  {Simon}},\ }\href@noop {} {\emph {\bibinfo {title} {Trace Ideals and Their
  Applications}}},\ \bibinfo {edition} {2nd}\ ed.,\ \bibinfo {series}
  {Mathematical Surveys and Monographs}, Vol.\ \bibinfo {volume} {120}\
  (\bibinfo  {publisher} {American Mathematical Society},\ \bibinfo {address}
  {Providence, RI},\ \bibinfo {year} {2005})\BibitemShut {NoStop}%
\bibitem [{\citenamefont {Reed}\ and\ \citenamefont {Simon}(1980)}]{ReedSimon}%
  \BibitemOpen
  \bibfield  {author} {\bibinfo {author} {\bibfnamefont {M.}~\bibnamefont
  {Reed}}\ and\ \bibinfo {author} {\bibfnamefont {B.}~\bibnamefont {Simon}},\
  }\href@noop {} {\emph {\bibinfo {title} {Methods of Modern Mathematical
  Physics, Vol. I: Functional Analysis}}},\ \bibinfo {edition} {revised and
  enlarged}\ ed.\ (\bibinfo  {publisher} {Academic Press},\ \bibinfo {address}
  {San Diego},\ \bibinfo {year} {1980})\ \bibinfo {note} {chap.
  VII}\BibitemShut {NoStop}%
\bibitem [{Rep()}]{Reproducibility}%
  \BibitemOpen
  \href@noop {} {}\bibinfo {note} {See the ancillary reproducibility files
  accompanying this preprint for the data, software, higher-order checks, and
  uncertainty diagnostics.}\BibitemShut {Stop}%
\bibitem [{\citenamefont {Codello}\ \emph {et~al.}(2018)\citenamefont
  {Codello}, \citenamefont {Safari}, \citenamefont {Vacca},\ and\ \citenamefont
  {Zanusso}}]{Codello}%
  \BibitemOpen
  \bibfield  {author} {\bibinfo {author} {\bibfnamefont {A.}~\bibnamefont
  {Codello}}, \bibinfo {author} {\bibfnamefont {M.}~\bibnamefont {Safari}},
  \bibinfo {author} {\bibfnamefont {G.~P.}\ \bibnamefont {Vacca}},\ and\
  \bibinfo {author} {\bibfnamefont {O.}~\bibnamefont {Zanusso}},\ }\href
  {https://doi.org/10.1140/epjc/s10052-017-5505-2} {\bibfield  {journal}
  {\bibinfo  {journal} {Eur. Phys. J. C}\ }\textbf {\bibinfo {volume} {78}},\
  \bibinfo {pages} {30} (\bibinfo {year} {2018})}\BibitemShut {NoStop}%
\bibitem [{\citenamefont {Yang}(1952)}]{Yang}%
  \BibitemOpen
  \bibfield  {author} {\bibinfo {author} {\bibfnamefont {C.~N.}\ \bibnamefont
  {Yang}},\ }\href {https://doi.org/10.1103/PhysRev.85.808} {\bibfield
  {journal} {\bibinfo  {journal} {Phys. Rev.}\ }\textbf {\bibinfo {volume}
  {85}},\ \bibinfo {pages} {808} (\bibinfo {year} {1952})}\BibitemShut
  {NoStop}%
\bibitem [{\citenamefont {Cardy}(1996)}]{Cardy}%
  \BibitemOpen
  \bibfield  {author} {\bibinfo {author} {\bibfnamefont {J.}~\bibnamefont
  {Cardy}},\ }\href@noop {} {\emph {\bibinfo {title} {Scaling and
  Renormalization in Statistical Physics}}}\ (\bibinfo  {publisher} {Cambridge
  University Press},\ \bibinfo {address} {Cambridge},\ \bibinfo {year}
  {1996})\BibitemShut {NoStop}%
\bibitem [{\citenamefont {Wegner}(1972)}]{Wegner}%
  \BibitemOpen
  \bibfield  {author} {\bibinfo {author} {\bibfnamefont {F.~J.}\ \bibnamefont
  {Wegner}},\ }\href {https://doi.org/10.1103/PhysRevB.5.4529} {\bibfield
  {journal} {\bibinfo  {journal} {Phys. Rev. B}\ }\textbf {\bibinfo {volume}
  {5}},\ \bibinfo {pages} {4529} (\bibinfo {year} {1972})}\BibitemShut
  {NoStop}%
\bibitem [{\citenamefont {Caselle}\ \emph {et~al.}(2002)\citenamefont
  {Caselle}, \citenamefont {Hasenbusch}, \citenamefont {Pelissetto},\ and\
  \citenamefont {Vicari}}]{CaselleIrrelevant}%
  \BibitemOpen
  \bibfield  {author} {\bibinfo {author} {\bibfnamefont {M.}~\bibnamefont
  {Caselle}}, \bibinfo {author} {\bibfnamefont {M.}~\bibnamefont {Hasenbusch}},
  \bibinfo {author} {\bibfnamefont {A.}~\bibnamefont {Pelissetto}},\ and\
  \bibinfo {author} {\bibfnamefont {E.}~\bibnamefont {Vicari}},\ }\href
  {https://doi.org/10.1088/0305-4470/35/23/305} {\bibfield  {journal} {\bibinfo
   {journal} {J. Phys. A: Math. Gen.}\ }\textbf {\bibinfo {volume} {35}},\
  \bibinfo {pages} {4861} (\bibinfo {year} {2002})},\ \Eprint
  {https://arxiv.org/abs/cond-mat/0106372} {arXiv:cond-mat/0106372}
  \BibitemShut {NoStop}%
\bibitem [{\citenamefont {Calabrese}\ \emph {et~al.}(2000)\citenamefont
  {Calabrese}, \citenamefont {Caselle}, \citenamefont {Celi}, \citenamefont
  {Pelissetto},\ and\ \citenamefont {Vicari}}]{CalabreseNonanalytic}%
  \BibitemOpen
  \bibfield  {author} {\bibinfo {author} {\bibfnamefont {P.}~\bibnamefont
  {Calabrese}}, \bibinfo {author} {\bibfnamefont {M.}~\bibnamefont {Caselle}},
  \bibinfo {author} {\bibfnamefont {A.}~\bibnamefont {Celi}}, \bibinfo {author}
  {\bibfnamefont {A.}~\bibnamefont {Pelissetto}},\ and\ \bibinfo {author}
  {\bibfnamefont {E.}~\bibnamefont {Vicari}},\ }\href
  {https://doi.org/10.1088/0305-4470/33/46/301} {\bibfield  {journal} {\bibinfo
   {journal} {J. Phys. A: Math. Gen.}\ }\textbf {\bibinfo {volume} {33}},\
  \bibinfo {pages} {8155} (\bibinfo {year} {2000})},\ \Eprint
  {https://arxiv.org/abs/hep-th/0005254} {arXiv:hep-th/0005254} \BibitemShut
  {NoStop}%
\bibitem [{\citenamefont {Flajolet}\ and\ \citenamefont
  {Sedgewick}(2009)}]{Flajolet}%
  \BibitemOpen
  \bibfield  {author} {\bibinfo {author} {\bibfnamefont {P.}~\bibnamefont
  {Flajolet}}\ and\ \bibinfo {author} {\bibfnamefont {R.}~\bibnamefont
  {Sedgewick}},\ }\href {https://doi.org/10.1017/CBO9780511801655} {\emph
  {\bibinfo {title} {Analytic Combinatorics}}}\ (\bibinfo  {publisher}
  {Cambridge University Press},\ \bibinfo {address} {Cambridge},\ \bibinfo
  {year} {2009})\BibitemShut {NoStop}%
\bibitem [{\citenamefont {Grunberg}(1980)}]{Grunberg}%
  \BibitemOpen
  \bibfield  {author} {\bibinfo {author} {\bibfnamefont {G.}~\bibnamefont
  {Grunberg}},\ }\href {https://doi.org/10.1016/0370-2693(80)90402-5}
  {\bibfield  {journal} {\bibinfo  {journal} {Phys. Lett. B}\ }\textbf
  {\bibinfo {volume} {95}},\ \bibinfo {pages} {70} (\bibinfo {year}
  {1980})}\BibitemShut {NoStop}%
\bibitem [{\citenamefont {Kompaniets}(2016)}]{KompanietsPrediction}%
  \BibitemOpen
  \bibfield  {author} {\bibinfo {author} {\bibfnamefont {M.~V.}\ \bibnamefont
  {Kompaniets}},\ }\href {https://doi.org/10.1088/1742-6596/762/1/012075}
  {\bibfield  {journal} {\bibinfo  {journal} {J. Phys.: Conf. Ser.}\ }\textbf
  {\bibinfo {volume} {762}},\ \bibinfo {pages} {012075} (\bibinfo {year}
  {2016})}\BibitemShut {NoStop}%
\bibitem [{\citenamefont {Bonanno}\ \emph {et~al.}(2023)\citenamefont
  {Bonanno}, \citenamefont {Cappelli}, \citenamefont {Kompaniets},
  \citenamefont {Okuda},\ and\ \citenamefont {Wiese}}]{Bonanno}%
  \BibitemOpen
  \bibfield  {author} {\bibinfo {author} {\bibfnamefont {C.}~\bibnamefont
  {Bonanno}}, \bibinfo {author} {\bibfnamefont {A.}~\bibnamefont {Cappelli}},
  \bibinfo {author} {\bibfnamefont {M.}~\bibnamefont {Kompaniets}}, \bibinfo
  {author} {\bibfnamefont {S.}~\bibnamefont {Okuda}},\ and\ \bibinfo {author}
  {\bibfnamefont {K.~J.}\ \bibnamefont {Wiese}},\ }\href
  {https://doi.org/10.21468/SciPostPhys.14.5.135} {\bibfield  {journal}
  {\bibinfo  {journal} {SciPost Phys.}\ }\textbf {\bibinfo {volume} {14}},\
  \bibinfo {pages} {135} (\bibinfo {year} {2023})},\ \Eprint
  {https://arxiv.org/abs/2210.03051} {arXiv:2210.03051} \BibitemShut {NoStop}%
\bibitem [{\citenamefont {Cappelli}\ \emph {et~al.}(2019)\citenamefont
  {Cappelli}, \citenamefont {Maffi},\ and\ \citenamefont
  {Okuda}}]{CappelliMaffiOkuda}%
  \BibitemOpen
  \bibfield  {author} {\bibinfo {author} {\bibfnamefont {A.}~\bibnamefont
  {Cappelli}}, \bibinfo {author} {\bibfnamefont {L.}~\bibnamefont {Maffi}},\
  and\ \bibinfo {author} {\bibfnamefont {S.}~\bibnamefont {Okuda}},\ }\href
  {https://doi.org/10.1007/JHEP01(2019)161} {\bibfield  {journal} {\bibinfo
  {journal} {J. High Energy Phys.}\ }\textbf {\bibinfo {volume}
  {2019}}\bibfield  {number} {\bibinfo  {number} { (01)},\ \bibinfo {pages}
  {161}},\ }\Eprint {https://arxiv.org/abs/1811.07751} {arXiv:1811.07751}
  \BibitemShut {NoStop}%
\bibitem [{\citenamefont {Baker}\ and\ \citenamefont
  {Graves-Morris}(1996)}]{BakerPade}%
  \BibitemOpen
  \bibfield  {author} {\bibinfo {author} {\bibfnamefont {G.~A.}\ \bibnamefont
  {Baker}, \bibfnamefont {Jr.}}\ and\ \bibinfo {author} {\bibfnamefont
  {P.}~\bibnamefont {Graves-Morris}},\ }\href
  {https://doi.org/10.1017/CBO9780511530074} {\emph {\bibinfo {title} {Pad\'e
  Approximants}}},\ \bibinfo {edition} {2nd}\ ed.,\ \bibinfo {series}
  {Encyclopedia of Mathematics and its Applications}, Vol.~\bibinfo {volume}
  {59}\ (\bibinfo  {publisher} {Cambridge University Press},\ \bibinfo
  {address} {Cambridge},\ \bibinfo {year} {1996})\BibitemShut {NoStop}%
\end{thebibliography}%
\end{document}